\documentclass[aps,prx,reprint,superscriptaddress,longbibliography,floatfix]{revtex4-2}
\usepackage{amsmath,amssymb,bm,graphicx,xcolor,array}
\usepackage[colorlinks=true,linkcolor=blue!50!black,citecolor=blue!50!black,urlcolor=blue!50!black]{hyperref}
\usepackage{braket}
\newcommand{\hc}{\text{H.c.}}
\newcommand{\gp}{\gamma_\phi}
\newcommand{\st}{\sigma_t}

\definecolor{cinnamon}{rgb}{0.82, 0.41, 0.12}
\definecolor{brown}{rgb}{0.65, 0.16, 0.16}

\newcommand{\cellbox}[2]{\parbox[t]{#1}{\raggedright\strut#2\strut}}
\graphicspath{{./figures/}}
\begin{document}

\title{How much pure dephasing can a quantum photonic neural network tolerate?}

\author{Matthew Kozma}
\author{Stephen Hughes}
\affiliation{Department of Physics, Engineering Physics and Astronomy, Queen's University, Kingston, Ontario K7L 3N6, Canada}

\date{\today}

\begin{abstract}
Pure dephasing is the decoherence that every solid-state quantum emitter experiences, from quantum dots to color centers.
Quantum photonic neural networks (QPNNs) and related processors use such emitters as nonlinear nodes between trainable linear
meshes, a promising route to deterministic photonic quantum gates, yet no network-level model includes emitter pure dephasing,
and whether training can compensate for it has been unknown. We show that it cannot. For two-level emitters chirally coupled to
a waveguide, we develop a network-level treatment that includes pure dephasing exactly in the coherent sector and to first order
in the incoherent sector, validate it against an all-orders matrix-product-state calculation, and apply it to a controlled-Z (CZ)
gate and Bell-state analyzers with up to three nonlinear layers. Emitter-based gates lose their advantage over linear optics at
a pure-dephasing rate of only $\gp\approx0.017\gamma$, five to ten times below that of the best present waveguide-coupled quantum
dots, even for perfect waveguide coupling. Neither training, time gating nor network depth recovers the loss, and the strongest
engineered alternative, repeated scattering off one emitter with a temporal trap, loses its advantage by $\gp\approx0.005\gamma$.
The reason is general. Pure dephasing leaves the nonlinear phase intact but creates incoherent scattering events that stay in
the circuit, arrive with the signal and carry no nonlinear interference. All results collapse onto a single budget law, in which
the fidelity falls toward a task-dependent fallback in proportion to the probability of such an event, set by the ratio of the
pure-dephasing rate to the radiative rate. The law converts into hardware targets, and a CZ gate needs a five- to thirtyfold
larger radiative rate than present devices. The cost of pure dephasing cannot be trained away; it must be engineered away,
through Purcell enhancement and fewer emitter passages.
\end{abstract}

\maketitle

\section{Introduction}\label{sec:intro}

Photons are natural carriers of quantum information, but they do not interact, and two-photon gates built from
linear optics and measurement are probabilistic~\cite{KLM2001,Carolan2015,Bartolucci2023}. A single quantum emitter coupled
to a waveguide supplies the missing nonlinearity at the level of single
photons~\cite{Chang2014,Lodahl2015InterfacingNanostructures,RevModPhys.89.021001,Lodahl2017,RevModPhys.95.015002,Uppu2021},
and near-deterministic emitter--waveguide coupling~\cite{Lund-Hansen2008,PhysRevLett.113.093603,10.1063/1.5117888} and chiral,
direction-selective  
coupling~\cite{Petersen2014,Sllner2015,Coles2016,PhysRevLett.117.240501}
are
now well established. 
A chirally coupled two-level emitter can scatter only one photon at a time, so it imprints a $\pi$
conditional phase between one- and two-photon inputs, the ideal Kerr
response~\cite{PhysRevLett.98.153003,PhysRevA.76.062709,PhysRevA.82.063821,ShenShen2015,Nysteen2015,PhysRevX.10.031011,Ralph2015,KozmaHughesLetter}. 

Quantum photonic neural networks (QPNNs) build on such
nonlinear nodes, interleaving them with trainable linear meshes and training the network to implement gates, state
preparation or measurements~\cite{Steinbrecher2019,Ewaniuk2023,Ewaniuk2025,Basani2025,QPNN2026}. In parallel, a line of
work has shown how the wave-packet distortion that limits a single passive two-level gate~\cite{Shapiro2006,Nysteen2017}
can be overcome with several emitters, optimized pulse shapes or repeated
scattering~\cite{Ralph2015,BrodCombes2016,Schrinski2022,Yang2022,LevyYeyati2025,Pettersson2026}. Experiments now
place a quantum dot between programmable linear interferometers~\cite{Nielsen2025} and sort one- and two-photon
components beyond the linear-optics limit~\cite{Nielsen2026sorting}, building on photon--photon interactions mediated
by a single dot~\cite{Javadi2015,PhysRevLett.126.023603,LeJeannic2022,Trschmann2019,Staunstrup2024}; quantum dots also serve as
reconfigurable elements of linear circuits~\cite{McCaw2024} and as sources of photonic cluster states~\cite{Istrati2020}.

Solid-state emitters, however, are not ideal two-level systems, and their decoherence has been studied for more than two
decades. In quantum dots, four-wave-mixing and photoluminescence experiments revealed a sharp zero-phonon line (ZPL) on a
broad acoustic-phonon sideband and its temperature-dependent broadening~\cite{Borri2001,PhysRevB.63.155307,Favero2003}, which
the independent-boson model and its extensions explain~\cite{Krummheuer2002,WilsonRae2002,PhysRevB.66.165312,Muljarov2004}.
Phonons also damp coherent driving and dress the emitter in
cavities~\cite{PhysRevLett.91.127401,PhysRevLett.104.017402,Kaer2010,McCutcheonNazir2010,PhysRevLett.106.247403,Ulrich2011,RoyHughes2011PRX,Hughes2011PRB,Weiler2012,NazirMcCutcheon2016},
and they limit the coherence and indistinguishability of the emitted
photons~\cite{Santori2002,Kiraz2004,Thoma2016,IlesSmith2017,PhysRevLett.118.253602,GustinHughes2017,PhysRevB.98.045309,Tighineanu2018,Denning2020},
while charge noise in the environment makes the transition wander~\cite{Kuhlmann2013}. 

% FIG 1

\begin{figure}[t]
\centering\includegraphics[width=\columnwidth]{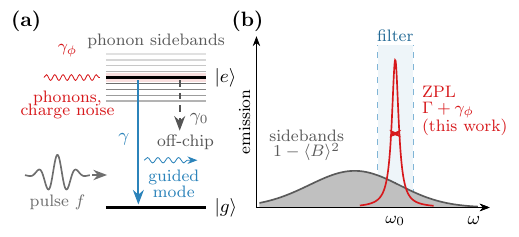}
\caption{The quantum dot emitter model. (a) A two-level emitter, driven by a pulse $f$, decays into the guided mode at rate $\gamma$
and into other channels (off-chip decay) at rate $\gamma_0$; phonons and charge noise cause emitter pure dephasing at rate
$\gp$, which randomizes the phase of the emitter coherence without changing its population. Grey lines indicate the
phonon-assisted transitions that form the sidebands (not modeled), below $|e\rangle$ with phonon emission, the only ones
available at low temperature (darker), and above with thermally activated phonon absorption (lighter). (b) Emission spectrum. The
zero-phonon line (ZPL), of width $\Gamma+\gp$ with $\Gamma=\gamma+\gamma_0$, is treated exactly in this work; the phonon sidebands
(grey, total weight $1-\langle B\rangle^2$) are not modeled, reduce the coherent response by the Franck--Condon factor
$\langle B\rangle^2$ ($\langle B\rangle^4$ at two photons), and are removed by spectral filtering~\cite{Dusanowski2022,Denning2020}.}
\label{fig:emitter}
\end{figure}

Near-transform-limited linewidths and
highly indistinguishable photons are nonetheless now routinely achieved~\cite{Matthiese,Kuhlmann2015,Somaschi2016,Ding2016,Pedersen2020}. 
For few-photon pulses much longer than the phonon correlation time (about a picosecond), these processes act on the ZPL as
\emph{emitter pure dephasing} at a rate $\gp$, 
which randomizes the phase of the
emitter coherence without changing its population (Fig.~\ref{fig:emitter}). The phonon sidebands enter instead as a
temperature-dependent
Franck--Condon factor $\langle B\rangle^2$ ($\langle B\rangle^4$ for two photons) and can be removed by spectral
filtering~\cite{Dusanowski2022,Denning2020}. Radiative decay into the guided mode ($\gamma$) and decay into other channels
($\gamma_0$) also damp the coherence; throughout, ``pure dephasing'' refers to the emitter process at rate $\gp$ alone, not
to dephasing of the photonic modes.
Even the best waveguide-coupled dots, from a few groups worldwide, reach only $\gp/\Gamma\approx0.1$--$0.17$, with $\Gamma$
the total decay rate, while values of order unity or larger are typical (Sec.~\ref{sec:budget})~\cite{Thyrrestrup2018,Pedersen2020,Staunstrup2024}.

In a recent Letter~\cite{KozmaHughesLetter}, we included emitter pure dephasing exactly in two-photon scattering from
a chirally coupled emitter. The two-photon amplitude follows in closed form. The conditional phase stays pinned at $\pi$
at every pure-dephasing rate examined, while the amplitude that carries it is extinguished, so 
\emph{pure dephasing does not rotate the
nonlinear phase but reweights the node between photon-number sectors}. The standard factorization of two-photon
correlators, exact for any loss, fails already at first order in $\gp$.
Continuous-wave chiral nonlinear optics and all-optical control draw on the same
interaction~\cite{Dufresne2026a,Dufresne2026b}; there, too, the chiral phase shift has been found robust to
pure dephasing~\cite{Dufresne2026a}, while the coherent fraction that carries it decreases.

What this means for a trained network is not known. A network could in principle compensate an imperfect node, since its
meshes re-route light, depth can correct distortion, and time gating rejects unwanted photons. Moreover, the incoherently
scattered light is not lost; emitter pure dephasing returns it to the waveguide, where it keeps propagating and
interfering through later layers. No existing model can answer the question. Every QPNN model to date either replaces
the emitter by an idealized nonlinear unitary,
a lossless phase that depends only on the photon number in a mode and leaves
the pulse shape untouched~\cite{Steinbrecher2019,Ewaniuk2023,Ewaniuk2025,Basani2025}, 
or keeps the
full pulsed scattering of a two-level emitter without pure dephasing~\cite{QPNN2026} (Table~\ref{tab:audit}), and the
engineered gates above are likewise designed at $\gp=0$, with a supplementary analysis in Ref.~\cite{Yang2022} as the
exception. With quantum dots now operating inside programmable circuits, the question has become practical. At what
pure-dephasing rate does an emitter-based network stop outperforming linear optics, and can training, gating or depth
raise that rate?

\begin{figure*}[t]
\centering\includegraphics[width=\textwidth]{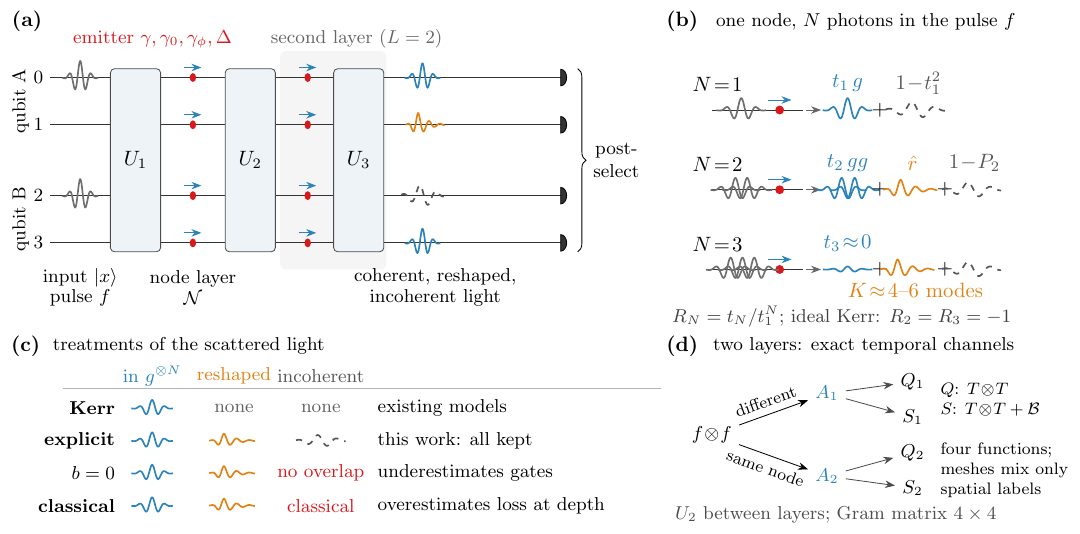}
\caption{The networks and the node. (a) Dual-rail network. Each photonic qubit is one photon shared between two waveguide
modes, or rails: modes $0$ and $1$ encode the logical states $|0\rangle$ and $|1\rangle$ of qubit A, and modes $2$ and $3$
those of qubit B. The input $|x\rangle=|x_Ax_B\rangle$ is a logical basis state with both photons in the Gaussian temporal mode $f$
(drawn for $|00\rangle$, photons in modes $0$ and $2$). The photons pass through programmable linear meshes $U_1$, $U_2$, $U_3$,
passive interferometers of beam splitters and phase shifters that each apply a trainable $4\times4$ unitary to the modes,
separated by node layers $\mathcal N$ with one chirally coupled emitter in every mode (dot; the arrow marks the coupled
direction); the shaded region marks the second node layer ($L=2$). Each emitter has radiative decay $\gamma$, off-chip decay
$\gamma_0$, emitter pure dephasing $\gp$ and detuning $\Delta$. The logical information is carried by the photons alone; each
emitter acts as a nonlinear scatterer that starts and ends in its ground state. The output light is coherent (blue),
coherent but reshaped (orange) or incoherent (grey, dashed), and is postselected on one photon per qubit.
(b) One node acting on $N=1$, $2$, $3$ photons in the pulse $f$. A single photon leaves coherently in the mode $g$ with amplitude
$t_1$, or is scattered incoherently with probability $1-t_1^2$. A pair leaves in $g\otimes g$ with amplitude $t_2$, in a coherent but
reshaped part $\hat r$, or incoherently with probability $1-P_2$ [Eqs.~\eqref{eq:t1}--\eqref{eq:pairbudget}]. Three photons have
almost no amplitude in $g^{\otimes3}$ and spread over $K\approx4$--$6$ natural modes (Fig.~\ref{fig:three}); $R_N=t_N/t_1^N$ equals
$-1$ for an ideal Kerr node.
(c) Treatments of the scattered light, from the ideal Kerr node of existing models (no pure dephasing), through the explicit
method of this work, to the two simplifications of the classical-routing model (Sec.~\ref{sec:method}), both of which fail.
Dropping the incoherent sector's overlap with the target ($b=0$) underestimates gates, and routing incoherent photons
classically after a pure-dephasing jump overestimates the loss at depth.
(d) The exact temporal channels of a two-layer network. After the first layer, the pair amplitude $f\otimes f$ becomes
$A_1=(T\otimes T)(f\otimes f)$ if the photons pass different nodes and $A_2=(T\otimes T+\mathcal B)(f\otimes f)$ if they pass the same node,
with $T$ the single-photon map, Eq.~\eqref{eq:Tmap}, and $\mathcal B$ the bound-state term of Eq.~\eqref{eq:fp}. The second layer splits each
again into $Q_k$ ($T\otimes T$) and $S_k$ ($T\otimes T+\mathcal B$). The mesh $U_2$ mixes only spatial labels, so the network is described
exactly by these four temporal functions and their $4\times4$ Gram matrix (Appendix~\ref{app:channels}).}
\label{fig:schematic}
\end{figure*}

We address it in the architecture of existing QPNN proposals~\cite{Steinbrecher2019,Ewaniuk2023,Ewaniuk2025,Basani2025,QPNN2026},
passive linear meshes with emitter nodes, here two-level emitters chirally coupled to a waveguide and driven by Gaussian
pulses, as in the full pulsed model of Ref.~\cite{QPNN2026}. Schemes with optimized pulse shapes or active pulse
trapping~\cite{Yang2022,Pettersson2026} lie outside this setting, and we test the repeated-scattering scheme explicitly in
Sec.~\ref{sec:discussion}. 
We consider
the two task classes of QPNNs (Fig.~\ref{fig:schematic}): (i) a \emph{coherent gate} (the controlled-Z, CZ) must leave its
output coherent and mode-matched for later processing, and (ii) a \emph{measurement} (a Bell-state analyzer, BSA) needs only detection
statistics. Although these circuits are specific, the conclusions are general, because the mechanism we identify,
\emph{incoherent events that carry no nonlinear interference}, depends only on the node physics and on the fidelity each task
retains after such an event, its 
\emph{classical fallback}; the two tasks bracket that fallback 
(about $0.28$ for a gate and $0.5$
for a Bell measurement).  We
treat networks of up to three nonlinear layers with two photons, and the node itself with up to three photons.

We show, in order, that (i) emitter pure dephasing is equivalent to off-chip decay in the coherent sector, for any
photon number, and the network-level $\pi$ exists only in a bounded window of pulse widths; (ii) including pure
dephasing correctly requires keeping the incoherent sector's coherent overlap with the target (for gates) and its
coherent propagation through later layers (for deep networks), for which we give a validated method;
(iii) emitter-based gates lose their advantage over linear optics at $\gp\approx0.017\gamma$, and training, gating and depth do not
recover it; (iv) a budget law quantifies the loss and converts it into hardware targets. These findings 
have a significant influence on the practical development of future QPNNs, and set stringent requirements on the quality of the quantum dot emitters. 

The remainder of the paper is organized as follows. Section~\ref{sec:node} introduces the emitter model and the node along with two results: the
equivalence between pure dephasing and off-chip decay, and the three-photon response of the node. Section~\ref{sec:method} presents the method, why two natural approximations fail,
and its validation. Sections~\ref{sec:cz} and \ref{sec:bsa} treat the CZ and the BSA, including networks with fewer
emitters. Section~\ref{sec:budget} derives the pure-dephasing budget law, converts it into hardware targets and compares
them with measured devices, and Sec.~\ref{sec:discussion} discusses the scope of the conclusions.
Appendices~\ref{app:me}--\ref{app:equiv} give the Fock-state master equation, the closed-form node, the temporal
channels, the jump expansion, training, the BSA definitions, why the approximate treatment fails, and the proof of the
equivalence; Appendix~\ref{app:mps} checks the first-order method against an all-orders (\emph{exact}) matrix-product-state calculation.

\def\colOneW{0.26\columnwidth} % Was 0.26 with column 3
\def\colTwoW{0.64\columnwidth} % Was 0.45 with column 3
\begin{table}[t]
\caption{The nonlinear node in existing QPNN models. None includes emitter pure dephasing. $\Sigma(\varphi)$ applies a phase $\varphi$
when two photons occupy a mode ($\varphi=\pi$ for an ideal Kerr node).}
\label{tab:audit}
\begin{ruledtabular}
\begin{tabular}{ll}%l}
\cellbox{\colOneW}{Model} & \cellbox{\colTwoW}{Node}\\\hline% & \cellbox{0.19\columnwidth}{Emitter pure dephasing}\\ \hline
\cellbox{\colOneW}{Steinbrecher \textit{et al.}~\cite{Steinbrecher2019}} & \cellbox{\colTwoW}{ideal Kerr phase}\\% & \cellbox{0.19\columnwidth}{none}\\
\cellbox{\colOneW}{Ewaniuk \textit{et al.}~\cite{Ewaniuk2023}} & \cellbox{\colTwoW}{Kerr phase $\Sigma(\varphi)$, imperfection $\varphi<\pi$}\\% & \cellbox{0.19\columnwidth}{none}\\
\cellbox{\colOneW}{Ewaniuk \textit{et al.}~\cite{Ewaniuk2025}} & \cellbox{\colTwoW}{$\Lambda$-system photon subtraction~\cite{Basani2025}, diagonal unitary} \\%& \cellbox{0.19\columnwidth}{none}\\
\cellbox{\colOneW}{Basani \textit{et al.}~\cite{Basani2025}} & \cellbox{\colTwoW}{$\Lambda$ system in a cavity, single-mode limit} \\%& \cellbox{0.19\columnwidth}{none}\\
\cellbox{\colOneW}{Boras Vazquez \textit{et al.}~\cite{QPNN2026}} & \cellbox{\colTwoW}{full pulsed two-level scattering, wavefunctions propagated (as in Ref.~\cite{Nysteen2017})} \\%& \cellbox{0.19\columnwidth}{none}\\
\end{tabular}
\end{ruledtabular}
\end{table}

% ======================================================================
\section{The emitter with pure dephasing as a network node}\label{sec:node}
% ======================================================================

\subsection{Model}
We follow the pure dephasing model of Ref.~\cite{KozmaHughesLetter}. A two-level emitter, $\sigma^-=|g\rangle\langle e|$, with transition
frequency $\omega_0$ (Fig.~\ref{fig:emitter}) is coupled to a chiral one-dimensional waveguide continuum within the rotating-wave and
first Markov approximations~\cite{PhysRevLett.98.153003,PhysRevA.82.063821,Lodahl2017}. It decays into the guided mode at rate $\gamma$,
into other channels (such as off-chip decay) at rate $\gamma_0$~\cite{PhysRevB.75.205437}, and undergoes pure dephasing at rate $\gp$;
we write $\Gamma=\gamma+\gamma_0$ for the total decay rate, so that $\gamma=\beta\Gamma$. The guided field obeys the input--output relation
\begin{equation}
a_{\rm out}(\tau)=a_{\rm in}(\tau)-i\sqrt\gamma\,\sigma^-(\tau),
\label{eq:io}
\end{equation}
and decay into other channels and pure dephasing enter through the Lindblad dissipators
\begin{equation}
\begin{split}
&\gamma_0\,\mathcal D[\sigma^-]\rho+\gp\,\mathcal D[\sigma^+\sigma^-]\rho,\\
&\mathcal D[L]\rho=L\rho L^\dagger-\tfrac12\{L^\dagger L,\rho\}.
\end{split}
\label{eq:diss}
\end{equation}

Pure dephasing can equivalently be modeled as classical multiplicative noise
 $\xi(\tau)\sigma^+\sigma^-$ with $\langle\xi(\tau)\xi(\tau')\rangle=\gp\,\delta(\tau-\tau')$, which
randomizes the phase of the emitter coherence without changing its population~\cite{KozmaHughesLetter}. For a pulse with carrier
frequency $\omega_c$, the emitter coherence then decays, in the frame rotating at $\omega_c$, as $e^{-\zeta\tau}$ with the complex rate
\begin{equation}
\zeta=i\Delta+(\gamma+\gamma_0+\gp)/2,\qquad \Delta=\omega_0-\omega_c,
\label{eq:zeta}
\end{equation}
where $\Delta$ is the detuning of the emitter transition from the pulse carrier. 

The input is an $N$-photon Fock pulse
\begin{equation}
|N_f\rangle=\frac{1}{\sqrt{N!}}\Big[\int d\tau\,f(\tau)\,a_{\rm in}^\dagger(\tau)\Big]^N|0\rangle,
\label{eq:fock}
\end{equation}
with $\int d\tau\,|f(\tau)|^2=1$, and throughout we use Gaussian pulses
\begin{equation}
f(\tau)=\pi^{-1/4}\,\st^{-1/2}\,e^{-\tau^2/(2\st^2)},
\label{eq:pulse}
\end{equation}
where $\st$ is the amplitude width, so that $|f|^2$ has standard deviation $\st/\sqrt2$ and intensity full width at half maximum
$2\sqrt{\ln2}\,\st\approx1.665\,\st$, and  the pulse width $\sigma_p$ of Ref.~\cite{QPNN2026} is $\sigma_p=\sqrt2\,\st$. We quote pulse widths as
$\gamma\st$. 
%For a single photon of frequency $\omega$, the coherent transmission is~\cite{KozmaHughesLetter}
For a weak monochromatic field at frequency $\omega$, or equivalently for each frequency component of a single-photon pulse,
the coherent transmission is~\cite{KozmaHughesLetter}
% LAB FRAME IS BETTER
\begin{equation}
t(\omega)=1-\frac{\gamma}{(\gamma+\gamma_0+\gp)/2-i(\omega-\omega_0)},
\label{eq:tw}
\end{equation}
which on resonance is real, $t(\omega_0)=(\gamma_0+\gp-\gamma)/(\gamma+\gamma_0+\gp)$, and vanishes at $\gamma_0+\gp=\gamma$.

% \begin{equation}
% t(\omega)=1-\frac{\gamma}{(\gamma+\gamma_0+\gp)/2-i(\omega-\Delta)},
% \label{eq:tw}
% \end{equation}
% which on resonance is real, $t=(\gamma_0+\gp-\gamma)/(\gamma+\gamma_0+\gp)$, and vanishes at $\gamma_0+\gp=\gamma$.

%\subsection{Coherent-sector equivalence of dephasing and loss} 
\textit{Dephasing as loss in the coherent sector.}
The rates $\gamma_0$ and $\gp$ enter the coherent amplitudes only through $\zeta$, and the jump terms of both
Lindblad channels vanish in the coherent block. The coherent $N$-photon output of an emitter with pure dephasing therefore equals that
of an emitter with off-chip decay \mbox{$\gamma_0\rightarrow \gamma_0 + \gp$} and no pure dephasing, for any $N$ (Appendix~\ref{app:equiv}). The two differ only in the
incoherent light, which off-chip decay removes and pure dephasing returns to the waveguide.

\subsection{What a network sees} 
A network interferes photons in the temporal mode that a single photon leaves in. For an
input pulse $f(\tau)$, the coherent single-photon output is $Tf$, with the single-photon map
% \psi'(\tau) == 
\begin{equation}
(Tf)(\tau)=f(\tau)-\gamma\int_{-\infty}^{\tau}ds\,e^{-\zeta(\tau-s)}f(s),
\label{eq:Tmap}
\end{equation}
and the coherent two-photon output for a two-photon Fock pulse is~\cite{KozmaHughesLetter}
\begin{equation}
\begin{split}
f'(\tau_1,\tau_2)=\sqrt2\Big[&(Tf)(\tau_1)\,(Tf)(\tau_2)\\
&+\gamma\,e^{-\zeta|\tau_2-\tau_1|}\,C(\tau_{\min})^2\Big],
\end{split}
\label{eq:fp}
\end{equation}
where $\tau_1$ and $\tau_2$ are the detection times, $\tau_{\min}=\min(\tau_1,\tau_2)$, and
\begin{equation}
C(\tau)=-i\sqrt\gamma\int_{-\infty}^{\tau}ds\,e^{-\zeta(\tau-s)}f(s)
\label{eq:C}
\end{equation}
is the emitter coherence. 

The first term in Eq.~\eqref{eq:fp} describes two photons scattering independently, the second the
two-photon bound state that carries the nonlinearity; emitter pure dephasing enters both only through $\zeta$. Dividing by the
independent-scattering term gives the pointwise conditional ratio~\cite{KozmaHughesLetter}
\begin{equation}
\begin{split}
R_{\rm cond}(\tau_1,\tau_2)&=\frac{f'(\tau_1,\tau_2)}{\sqrt2\,(Tf)(\tau_1)(Tf)(\tau_2)}\\
&=1+\frac{\gamma\,e^{-\zeta|\tau_2-\tau_1|}C(\tau_{\min})^2}{(Tf)(\tau_1)(Tf)(\tau_2)},
\end{split}
\label{eq:Rcond}
\end{equation}
whose phase, for resonant real pulses, is exactly
$0$ or $\pi$~\cite{KozmaHughesLetter}. 

We project onto
the linear-output mode $g=Tf/\|Tf\|$, with the inner product $\langle h|k\rangle=\int d\tau\,h^*(\tau)\,k(\tau)$ and norm
$\|h\|=\langle h|h\rangle^{1/2}$, and describe the node by the mode-projected amplitudes and the coherent pair probability
\begin{align}
t_1&=\langle g|Tf\rangle=\|Tf\|,\label{eq:t1}\\
t_2&=\frac{1}{\sqrt2}\iint d\tau_1\,d\tau_2\;g^*(\tau_1)\,g^*(\tau_2)\,f'(\tau_1,\tau_2),\label{eq:t2}\\
P_2&=\frac12\iint d\tau_1\,d\tau_2\;|f'(\tau_1,\tau_2)|^2.\label{eq:P2}
\end{align}
Here $t_1^2$ is the probability that one photon leaves coherently in $g$; the rest, $1-t_1^2$, is scattered incoherently by pure
dephasing or, for $\gamma_0>0$, lost to other channels. $t_2$ is the amplitude for a pair to leave in $g\otimes g$, the state two
independently scattered photons would occupy, and $P_2$ is the probability that the pair stays coherent. For $\gamma_0=0$ a scattered
pair splits exactly as
\begin{equation}
1=|t_2|^2+\big(P_2-|t_2|^2\big)+\big(1-P_2\big),
\label{eq:pairbudget}
\end{equation}
into the part in $g\otimes g$, the coherent but reshaped part, and the incoherent part.

The nonlinearity itself is measured by the conditional amplitude ratio
\begin{equation}
R=t_2/t_1^2,
\label{eq:R}
\end{equation}
which compares the pair amplitude in $g\otimes g$ with that of two independently scattered photons, $t_1^2$. Thus $R=1$ for a linear
element and $R=-1$ for an ideal Kerr node; $\arg R$ is the conditional phase the network experiences, and $|R|$ the fraction of the
conditional amplitude that survives in the network mode. For $N$ photons, $t_N=(N!)^{-1/2}\langle g^{\otimes N}|f^{(N)}\rangle$ with the
coherent $N$-photon output $f^{(N)}$, and $R_N=t_N/t_1^N$.

\begin{figure*}[t]
\centering\includegraphics[width=\textwidth]{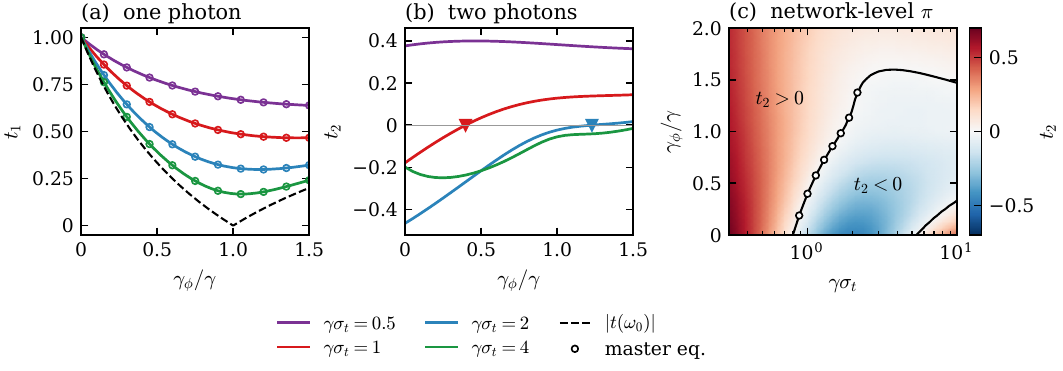}
\caption{Mode-projected node amplitudes and the window for a network-level $\pi$. (a) Mode-projected single-photon amplitude $t_1$ (lines, closed form; circles, Fock-state master equation)
and the monochromatic $|t(\omega_0)|$, which vanishes at $\gp=\gamma$ while $t_1$ does not. (b) Mode-projected pair amplitude $t_2$;
triangles mark sign changes. (c) $t_2$ over pulse width and pure-dephasing rate; $t_2<0$ is a network-level $\pi$, which exists
only for $\gamma\st\gtrsim0.8$ and closes under pure dephasing (circles, crossings from root finding).}
\label{fig:node}
\end{figure*}

While $\arg R_{\rm cond}$ stays at $\pi$, $|t_2|\le0.46$ even at $\gp=0$, and the network-level $\pi$ ($t_2<0$)
exists only for $\gamma\st\gtrsim0.8$ and closes under pure dephasing (Fig.~\ref{fig:node}). This fixes a working pulse range
$1\lesssim\gamma\st\lesssim3$. The same window sets the clock rate, because a time slot must hold the pulse and the emitter's decay
tail, $T_{\rm slot}\simeq6\st+7/\gamma$, i.e., $13/\gamma$--$25/\gamma$ over the working range ($2.4$--$4.6$~ns for
$1/\gamma$ equal to the measured lifetime $1/\Gamma=182$~ps~\cite{Thyrrestrup2018}, $0.30$--$0.57$~ns for $22.7$~ps~\cite{Liu2018}, that is, for $\beta=1$; for $\beta\approx0.5$ the slots roughly double), and the short-pulse edge of the window
sets a floor $T_{\rm slot}\gtrsim11.8/\gamma$, so shorter pulses cannot speed the network up. Raising $\gamma$ by Purcell
enhancement shortens the slot and lowers $\gp/\gamma$ together (Sec.~\ref{sec:budget}). Detuning does not help, because as $|\Delta|$
grows, $R$ leaves the real axis and spirals towards the linear value $+1$, never closer to $-1$ than at $\Delta=0$, so we set
$\Delta=0$ for the node and the CZ; in the BSA, detunings serve as a training parameter (Sec.~\ref{sec:bsa}).

\subsection{Three photons} 
\begin{figure*}[t]
\centering\includegraphics{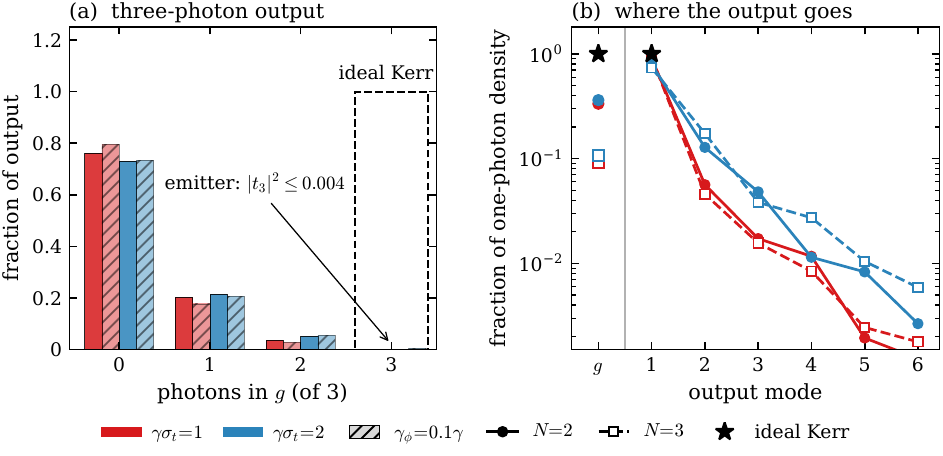}
\caption{Three photons per node give no three-photon $\pi$ and an output in the wrong mode (coherent sector, exact; $\Delta=0$). (a) Fraction of the coherent three-photon output with
$0$--$3$ photons in $g$, at $\gp=0$ (solid) and $0.1\gamma$ (hatched); the ideal Kerr node puts all three photons in $g$ (dashed),
the emitter $|t_3|^2\le0.004$. (b) Occupations of the natural modes of the output's one-photon density for $N=2$ (filled) and $3$
(open) at $\gp=0$, and, at the left, the fraction of that density in $g$; stars mark the ideal Kerr node. The conditional ratio $R_3=t_3/t_1^3$
stays between $-0.12$ and $+0.24$ for $\gp\le0.5\gamma$, against $-1$ for a Kerr node.}
\label{fig:three}
\end{figure*}

Networks in which three photons can meet at one node, such as multi-qubit gates and tree-type
cluster-state generators~\cite{Ewaniuk2025}, need the three-photon response of the node. By the equivalence above, its coherent output
with pure dephasing equals that of a lossy emitter without pure dephasing, which we compute exactly with a virtual cavity that emits
the three-photon pulse into the emitter~\cite{Kiilerich2019} (Appendix~\ref{app:node}). We find $|t_3|\le0.06$ at all pulse widths and
pure-dephasing rates examined ($\gamma\st=1$, $2$ and $\gp/\gamma=0$--$0.5$), against $t_3=-1$ for an ideal Kerr node, so at most
$|t_3|^2\approx0.4\%$ of three-photon events leave all three photons in $g$. There is no three-photon $\pi$;
$R_3$ stays between $-0.12$ and $+0.24$ (Fig.~\ref{fig:three}). The coherent output is nevertheless nearly single-mode, but in the
wrong mode; its dominant natural mode carries $74$--$93\%$ of the one-photon density, yet at most $11\%$ of that density lies in $g$.
We attribute this to saturation. A two-level emitter holds one excitation at a time, so photons arriving together largely pass while
it is excited and leave with a shape nearly orthogonal to $g$. Kerr models therefore fail most where multi-photon QPNN tasks rely on
them.

% ======================================================================
\section{Method for networks with pure dephasing}\label{sec:method}

\begin{figure*}[t]
\centering\includegraphics{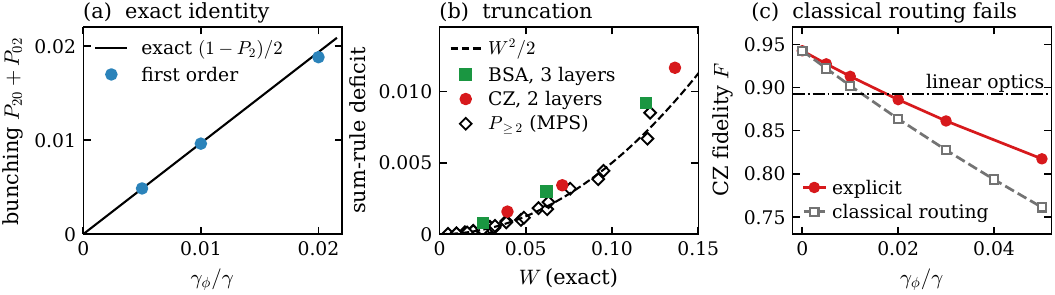}
\caption{Validation of the explicit first-order method, and failure of the approximate treatment. (a) Exact all-orders identity
for the smallest one-layer network (one emitter in each arm between two beam splitters), giving the pure-dephasing-induced bunching
$P_{20}+P_{02}=(1-P_2)/2$ (line), against the explicit first-order method (circles). (b) Probability-sum-rule deficit (Eq.~(\ref{eq:probSumRule})) of the
explicit method (filled symbols) against the exact incoherent weight $W$ (one minus the coherent weight), with the estimate
$W^2/2$ (dashed). Open diamonds show the probability $P_{\ge2}$ of two or more jumps, which first order omits, from the all-orders
matrix-product-state calculation (Appendix~\ref{app:mps}) for one emitter, two emitters in series, and one- and two-layer
networks. $P_{\ge2}$ follows $W^2/2$; the deficit of the explicit method exceeds it by a term linear in $W$, about $0.02W$, from
its time grid. (c) One-layer CZ fidelity ($\gamma\st=1$) from the explicit calculation and from the classical-routing model
(Sec.~\ref{sec:method}), which drops the incoherent sector's overlap with the target. The dash-dotted line is the linear optics result.}
\label{fig:method}
\end{figure*}

% ======================================================================
\subsection{Coherent sector}  
In general, a two-photon amplitude passing through a network of emitters could take an unlimited variety
of temporal shapes. For two photons and identical nodes it does not. A node acts on a pair either through the single-photon map
$T$ of Eq.~\eqref{eq:Tmap} on each photon, $T\otimes T$, when the photons are in different modes, or through the pair map
$T\otimes T+\mathcal B$ when they share a mode, where $\mathcal B$ is the bound-state term of Eq.~\eqref{eq:fp} extended linearly to arbitrary pair
amplitudes~\cite{KozmaHughesLetter} (Appendix~\ref{app:channels}). The meshes only redistribute the photons among the modes. Starting
from $f\otimes f$, the coherent amplitude is therefore a superposition of at most $2^L$ fixed temporal functions for $L$ nonlinear
layers, and the network reduces to the Gram matrix of these functions [Fig.~\ref{fig:schematic}(d)]. Pure dephasing enters $T$ and
$\mathcal B$ only through $\zeta$, so this description of the coherent sector is exact to all orders in $\gp$.

\subsection{Incoherent sector} 
We unravel the pure-dephasing term of Eq.~\eqref{eq:diss} into quantum jumps with operator
$\sqrt{\gp}\,\sigma^+\sigma^-$, as in a quantum-trajectory description. The output then splits into \emph{branches}, labeled by the
jump record $r$. The no-jump branch, $r=0$, is the coherent sector; 
 to first order, each remaining branch carries a single jump at emitter $k$ and time $s$, $r=(k,s)$.
% to first order, each branch with a single jump at emitter $k$ and time $s$, $r=(k,s)$. 
Each branch is a \emph{pure} two-photon state; branches with different records do not interfere, and each is
propagated exactly through the rest of the network (Appendix~\ref{app:jump}). The result is exact to first order in $\gp$, reliable
while the probability $W$ of an incoherent event satisfies $W\lesssim0.2$ (Fig.~\ref{fig:method}(b), Appendix~\ref{app:mps}), and keeps all interference after the jump.

\subsection{An approximate model, and why it fails} 
A natural approximate treatment, which we call the
\emph{classical-routing model}, keeps the incoherently scattered photons but makes two simplifications [Fig.~\ref{fig:schematic}(c)].
(i)~It gives them no overlap with the target, meaning that in the fidelity the overlap $b$ of the incoherent branches with the target state is
set to zero, while their probability of landing in the logical detection patterns is still counted. (ii)~It routes them
classically through the later meshes, from the emitter that scattered them, as photons only partially distinguishable from the
coherent light (overlap $\chi_g$ with $g$, Appendix~\ref{app:me}). Both simplifications fail. The first underestimates gate
fidelities, because a jump record is common to all logical inputs, so the branch stays coherent across them and keeps about half
its population in $g$; it moves the one-layer CZ crossover from $0.017\gamma$ to $0.012\gamma$ [Fig.~\ref{fig:method}(c)]. The second
overestimates the loss in deep networks, because after the jump the photon still propagates coherently; it overestimates two-layer
losses about twofold (Appendix~\ref{app:modelC}).

\subsection{Validation} 
The method reproduces an exact all-orders identity for the smallest one-layer network [the
pure-dephasing-induced bunching equals $(1-P_2)/2$] to within the first-order truncation [Fig.~\ref{fig:method}(a)], its
truncation follows the expected $W^2/2$ [Fig.~\ref{fig:method}(b)], and its incoherent photon's 
overlap with $g$ agrees with the value from the Fock-state master equation to within $1\%$ (Appendix~\ref{app:me}).
An independent all-orders (exact) calculation with matrix product states (Appendix~\ref{app:mps}), 
which uses neither the jump
expansion nor the temporal-channel reduction, reproduces the first-order jump branches through a second emitter layer. For the BSA with one and two nonlinear
layers, higher orders change $F$ and $F\eta$ by about $0.002$ and $\eta$ by about $0.004$ up to $\gp=0.02\gamma$. They lower $F$,
so first order slightly understates the cost of pure dephasing, and the thresholds we report are, if anything, optimistic.

% =======================================
\section{The CZ as a coherent gate}\label{sec:cz}
\begin{figure*}[t]
\centering\includegraphics{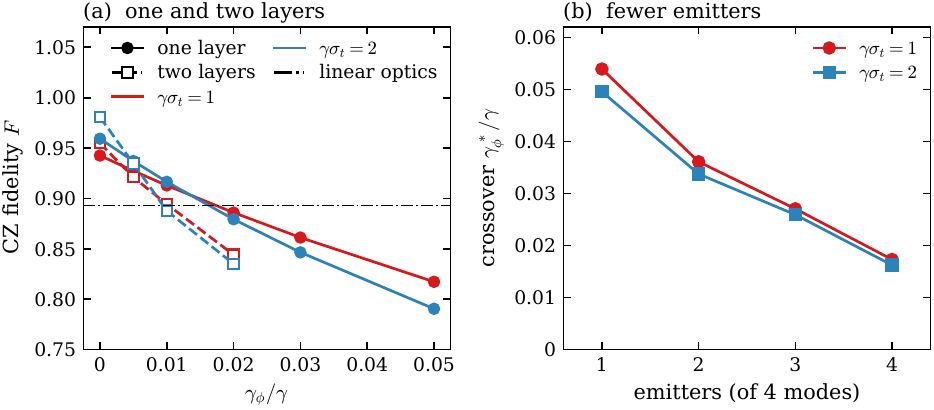}
\caption{Emitter pure dephasing in the CZ gate. (a) Explicit fidelity for one (filled circles) and two (open squares) nonlinear
layers at $\gamma\st=1$ and $2$; the dash-dotted line is linear optics ($F=0.893$). (b) Crossover $\gp^\ast$ with linear optics against the number of
emitters, with dispersion-matched lossless elements on the other modes; it is $0.017\gamma$, $0.027\gamma$, $0.036\gamma$ and $0.054\gamma$ for four,
three, two and one emitters at $\gamma\st=1$ (probability sum deficit $\le0.007$ throughout (Eq.~(\ref{eq:probSumRule}))).}
\label{fig:cz}
\end{figure*}

For the CZ, $F$ is the gate's process fidelity conditioned on detecting one photon per qubit, and $P$ the probability of that
detection pattern (Appendix~\ref{app:jump}). The dual-rail CZ with one nonlinear layer reaches a fidelity $F_0=0.943$ ($\gamma\st=1$) and $0.959$ ($\gamma\st=2$) without pure
dephasing; throughout, $F_0$ denotes a network's fidelity at $\gp=0$. Its layout contains the passive two-emitter gate of Nysteen \textit{et al.}~\cite{Nysteen2017} as a special case, whose
fidelity at $\gp=0$ is limited by opposing pulse-width requirements for one- and two-photon scattering; we use it as a
training seed (Appendix~\ref{app:training}).
As a baseline, the same circuit with the emitters replaced by linear elements ($t_1=t_2=1$), trained in the same way, reaches
$F=0.893$ at success probability $P=0.44$; we refer to this as linear optics. With pure dephasing, the trained CZ loses its
advantage over linear optics at $\gp^\ast=0.0174\gamma$ for
$\gamma\st=1$ and at $0.0163\gamma$ for $\gamma\st=2$ [Fig.~\ref{fig:cz}(a)]; the longer pulse starts higher but loses its advantage
slightly earlier. Staying within $0.01$ of $F_0$ requires $\gp/\gamma\approx3.3\times10^{-3}$ ($\gamma\st=1$) and $2.3\times10^{-3}$ ($\gamma\st=2$).

In a QPNN, training means choosing the settings of the linear meshes, the beam-splitter and phase-shifter parameters of each
$4\times4$ unitary, to maximize the task fidelity; we optimize them with a gradient-based method from several starting points
(Appendix~\ref{app:training}). Training directly under the explicit fidelity, that is, with pure dephasing included in the objective
rather than optimizing at $\gp=0$ and evaluating afterwards, gains at most $0.003$, so the meshes cannot compensate for pure
dephasing. A second nonlinear layer helps at $\gp=0$ but is worse than one for $\gp\gtrsim 0.004\gamma$, and beats linear optics
only up to $\gp\approx0.010\gamma$. 

Beyond one layer, training under the explicit fidelity is costly, because each jump branch then passes further nodes and the number
of temporal functions to track grows with every layer and jump time. We therefore train deeper networks under cheaper approximations, such as the coherent sector alone or the
classical-routing model of Sec.~\ref{sec:method}, and evaluate the trained networks with the explicit method. Their fidelities are
lower bounds on what training under the explicit fidelity could reach; since such training gains at most $0.003$ at one layer, we
expect the gap to be small.

Placing emitters only where the photons must meet, with dispersion-matched lossless elements (ring resonators of linewidth $\gamma$)
on the other modes, keeps $F_0$ unchanged with as few as two emitters while roughly doubling $\gp^\ast$. A single emitter triples it,
to $0.054\gamma$, at a cost of $0.01$ in $F_0$ [Fig.~\ref{fig:cz}(b)].

\textit{Off-chip decay versus pure dephasing.} By the equivalence, off-chip decay enters the coherent sector exactly as pure
dephasing does, but a photon lost to $\gamma_0$ is removed, so postselection discards the event rather than detecting it as
incoherent light. Off-chip decay therefore costs success probability, and pure dephasing costs fidelity. At equal rates $0.02\gamma$,
off-chip decay lowers $F$ by $0.003$ and pure dephasing by $0.057$, while off-chip decay $\gamma_0=0.2\gamma$ halves the success
probability ($0.39\to0.18$) at a fidelity cost of only $0.015$. The two effects add almost independently, so they belong in a
budget as separate line items~\cite{KozmaHughesLetter}.

% ======================================================================
\section{The Bell-state analyzer as a measurement}\label{sec:bsa}
% ======================================================================
\begin{figure*}[t]
\centering\includegraphics[width=\textwidth]{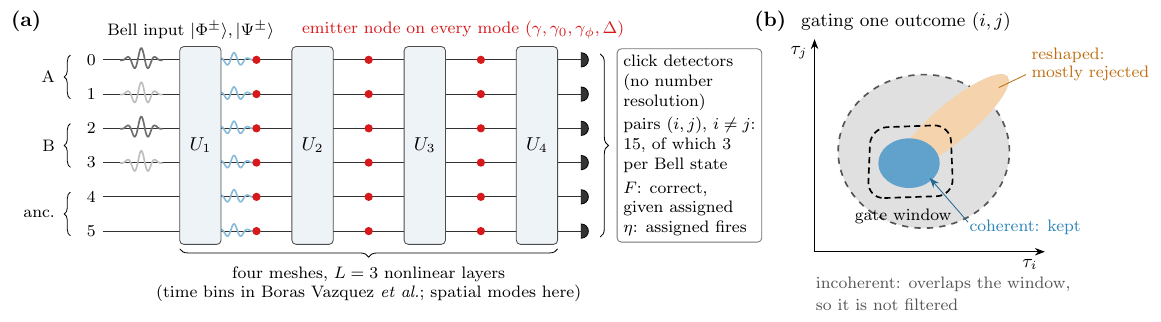}
\caption{The Bell-state analyzer and time gating. (a) The $M=6$-mode network of Boras Vazquez \textit{et al.}~\cite{QPNN2026} (their $N=6$). Qubits A and B are encoded in dual rail on
modes $0$--$3$, and modes $4$ and $5$ are ancillary vacuum modes (anc.). The input is drawn for $|\Phi^\pm\rangle$, a superposition of both
photons in modes $0$ and $2$ (dark pulses) and both in modes $1$ and $3$ (light pulses). The photons pass four meshes $U_1$--$U_4$ separated
by $L=3$ node layers with an emitter on every mode (the $L=4$ of Ref.~\cite{QPNN2026} counts the meshes). In Ref.~\cite{QPNN2026} the
layers are successive time bins through one node; here they are spatial modes, which is equivalent for the scattering. Click detectors,
which do not resolve photon number, register coincidences on pairs of distinct detectors $(i,j)$ ($15$ outcomes), three of which are
assigned to each Bell state (Appendix~\ref{app:bsa}). $F$ is the probability that the outcome is correct given that an assigned outcome
fires, and $\eta$ the probability that an assigned outcome fires. (b) Time gating for one assigned outcome $(i,j)$, sketched in the plane of the detection times
$\tau_i$ and $\tau_j$ of the two photons at detectors $i$ and $j$; the shaded regions indicate where the coincidence density of
each component is large. The correct, coherently scattered amplitude (blue) is concentrated where both photons arrive with the pulse. Components reshaped
by the nonlinearity (orange) are delayed by the emitter's re-emission and spread to later times, mostly outside the window. Photons
scattered incoherently by pure-dephasing jumps (grey) are re-emitted within about $1/\gamma$ of the pulse, with the shape $e_s(\tau)$ of
Eq.~\eqref{eq:es}, and so occupy the same region as the signal. A gate of level $c$ keeps the region where the correct-outcome density
exceeds $c$ times its maximum (dashed). It removes most of the reshaped light but little of the incoherent light, which is why gating
does not undo pure dephasing [Fig.~\ref{fig:bsa}(b)].}
\label{fig:bsaschem}
\end{figure*}

\begin{figure*}[t]
% small update here to get closer to Ivanna's numbers
 \centering\includegraphics{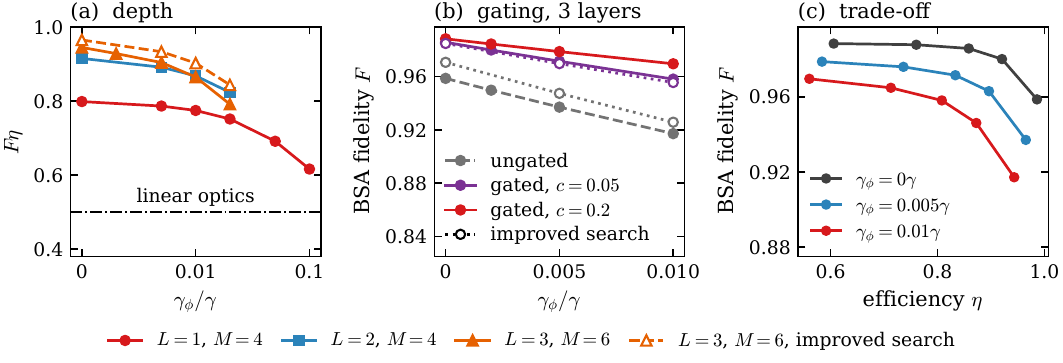}
\caption{Emitter pure dephasing in the BSA (explicit). Depth helps, by less as $\gp$ grows, and neither gating nor a better ideal
optimum undoes the loss. (a) Correct-outcome probability $F\eta$ for $L=1$--$3$ nonlinear layers and $M$ modes; the dash-dotted line
is linear optics ($0.5$). Open triangles: a three-layer network from the improved search (self-consistent outcome assignment and
signed detunings, Sec.~\ref{sec:bsa}), which starts higher and converges onto the others. At $\gp=0.02\gamma$ the exact incoherent weight
is $0.12$ ($L=2$) and $0.22$ ($L=3$), with probability sum-rule deficits of $1\%$ and about $3\%$ (Eq.~(\ref{eq:probSumRule})). (b) Gated and ungated fidelity, $L=3$, $M=6$,
for gate levels $c$; open symbols, the network from the improved search. (c) Trade-off between fidelity and efficiency as the gate
level varies, for the $L=3$, $M=6$ network of filled symbols.}
\label{fig:bsa}
\end{figure*}

Following Boras Vazquez \textit{et al.}~\cite{QPNN2026} (Fig.~\ref{fig:bsaschem}), we first reproduce their $\gp=0$ results by an
independent method, obtaining $F\eta=0.799$ and $0.912$ (both at $\eta=1.00$) against $0.79$ and $0.92$ for $M=4$ modes with one and two nonlinear
layers, and, for $M=6$ with three, $F=0.959$ at $\eta=0.988$
 against their $F=0.96$ at $\eta=0.999$~\cite{BorasVazquezPC} (their $L$ counts meshes, ours
nonlinear layers). Linear optics without ancilla photons is bounded by $F\eta=0.5$ for this task~\cite{Calsamiglia2001}. Pure dephasing lowers the correct-identification probability at every depth [Fig.~\ref{fig:bsa}(a)], and
\emph{time gating does not undo it}. At three layers and $\gp=0.01\gamma$, the ungated fidelity falls from $0.959$ to $0.917$
and the gated one ($c=0.05$, $\eta\approx0.85$) from $0.986$ to $0.958$, so gating removes only a third of the loss
[Fig.~\ref{fig:bsa}(b), (c)], because incoherently scattered photons arrive with the signal. Depth still pays for the
BSA, whose benefit from depth is distortion correction, but by less as $\gp$ grows. At $\gp=0.02\gamma$ every depth still beats one layer,
yet the third layer already costs more than it gains ($F\eta=0.79$ against $0.82$ for two layers), so the optimal depth falls as
pure dephasing rises, as the number of passages does for repeated scattering (Sec.~\ref{sec:discussion}).

\textit{Fewer emitters do not help the BSA.} For the CZ, placing emitters only where the photons must meet raised the
tolerable pure-dephasing rate at no cost (Sec.~\ref{sec:cz}). The BSA behaves differently (Table~\ref{tab:bypassdeep}). We
tested six two-layer layouts, each retrained at $\gp=0$ with dispersion-matched lossless elements on the bypassed modes
and evaluated explicitly. Fewer emitters do reduce the pure-dephasing loss at $0.01\gamma$, from $0.047$ with emitters
everywhere to as little as $0.013$, but every reduced layout gives up the benefit of depth at $\gp=0$ ($F\eta$ falls from
$0.92$ to $0.80$--$0.81$), a far larger cost; the losses would cross only near $\gp\approx0.04\gamma$, beyond the reliable
range of the method. Bypass helps when a task needs the nonlinearity only where photons meet, as the CZ does, not when
the benefit of depth comes from nonlinearity on every mode, as the BSA's distortion correction does. These are the two
design rules of Sec.~\ref{sec:discussion}.

\begin{table}[t]
\caption{Emitters on fewer modes in the two-layer $M=4$ BSA ($\gamma\st=2$, explicit first order; dispersion-matched lossless
elements on bypassed modes), giving the correct-outcome probability $F\eta$ at $\gp=0$ and $0.01\gamma$, the pure-dephasing loss, and the gated
fidelity ($c=0.2$) at $\gp=0.01\gamma$. Layouts give the emitters per layer; ``1'' rails denotes emitters on the modes encoding logical 1.
All layouts were retrained for this comparison, so the all-emitter network reaches $0.916$ against $0.912$ in the
benchmark above. Probability sum deficit $\le0.007$ throughout (Eq.~(\ref{eq:probSumRule})).}
\label{tab:bypassdeep}
\begin{ruledtabular}
\begin{tabular}{lcccc}
Layout & $F\eta(0)$ & $F\eta(0.01\gamma)$ & loss & gated $F(0.01\gamma)$\\ \hline
$4+4$ (all) & $0.916$ & $0.868$ & $0.047$ & $0.972$\\
$4+0$ & $0.796$ & $0.773$ & $0.023$ & $0.850$\\
$2+2$ (``1'' rails) & $0.796$ & $0.776$ & $0.020$ & $0.850$\\
$2+2$ (alternating) & $0.796$ & $0.784$ & $0.013$ & $0.859$\\
$4+2$ & $0.804$ & $0.773$ & $0.032$ & $0.866$\\
$2+4$ & $0.811$ & $0.781$ & $0.030$ & $0.902$\\
\end{tabular}
\end{ruledtabular}
\end{table}

The best network of Ref.~\cite{QPNN2026} draws its gate contours at $20\%$ of the largest amplitude over all
outcomes~\cite{BorasVazquezPC}, a slightly stricter gate than ours, which uses each outcome's own maximum (Appendix~\ref{app:bsa});
at matched efficiency it reaches $F=0.995$ at $\eta=0.864$, against $F=0.986$ at $\eta=0.86$ for our three-layer network. The
explicit fidelity of our network falls to $0.958$
at $\gp=0.01\gamma$, which triples the error, from $1.4\%$ to $4.2\%$,
at a pure-dephasing rate still about ten times below that of present devices. Even for a gated Bell measurement, the task most
tolerant of incoherent events, emitter pure dephasing is therefore a leading error source that cannot be neglected, even at these
very small rates.

Our search initially fixed the outcome assignment and used non-negative detunings. A self-consistent assignment, in which each
outcome is repeatedly reassigned to the Bell state it reports most often while the meshes are trained, raises $\eta$ to $0.999$ at
unchanged $F$; signed detunings, with opposite signs on two layers, then raise the fidelity to $F=0.971$ at $\eta=0.998$
($\gamma\st=1.5$, detunings $(0.75,-0.75,0)\gamma$), above the $F=0.96$ of Ref.~\cite{QPNN2026}.
A better ideal optimum buys no robustness. Under pure dephasing this network falls to $F=0.926$ at $\gp=0.01\gamma$ (gated,
$0.956$), against $0.917$ (gated, $0.958$) for the network of filled symbols in Fig.~\ref{fig:bsa}, and the two coincide within
$0.005$ at $0.02\gamma$.

\section{The pure-dephasing budget law and hardware targets}\label{sec:budget}

Every result of Secs.~\ref{sec:cz} and \ref{sec:bsa} follows from one decomposition. Each time a photon scatters off an emitter,
pure dephasing makes the scattering incoherent with probability $1-t_1^2\simeq \kappa\,\gp/\gamma$, where $\kappa(\gamma\st)$ is the time the
emitter spends excited per photon in units of $1/\gamma$ ($\kappa\approx2.2$ at $\gamma\st=1$ and $3.0$ at $\gamma\st=2$). In a network with $L$ nonlinear layers each of the two photons meets $L$ emitters, so, treating the photons as scattering
independently, the probability of at least one incoherent event anywhere in the network is approximately
\begin{equation}
W=1-t_1^{4L}\simeq2L\,\kappa(\gamma\st)\,\gp/\gamma .
\label{eq:W}
\end{equation}
When the photons share an emitter, saturation makes the exact probability somewhat smaller [Fig.~\ref{fig:method}(b)]; we use
Eq.~\eqref{eq:W} throughout, since it is in closed form.

\begin{figure*}[t]
\centering\includegraphics{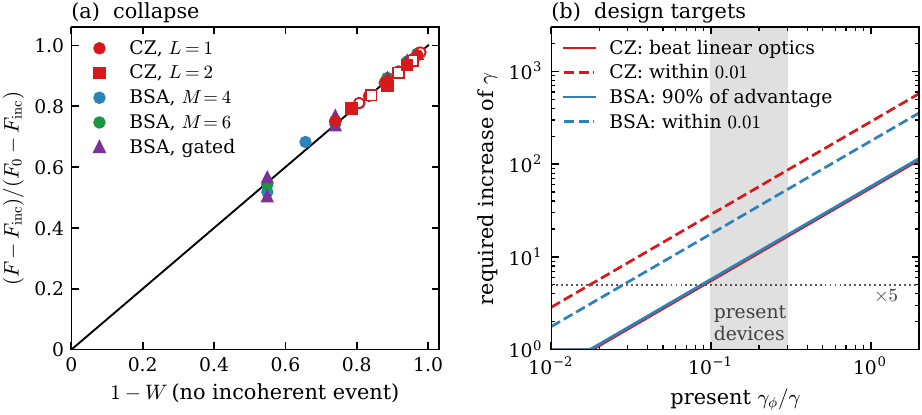}
\caption{The pure-dephasing budget law. (a) All explicit results collapse onto $F\simeq(1-W)F_0+WF_{\rm inc}$ (line), plotted against the
probability $1-W$ that no incoherent event occurs; open symbols $\gamma\st=1$, filled $\gamma\st=2$. (b) Required increase of the radiative
rate $\gamma$ at fixed $\gp$ for four targets, against the present $\gp/\gamma$; the shaded band marks present devices and the dotted line a fivefold Purcell
enhancement~\cite{PhysRevA.106.033514}.}
\label{fig:budget}
\end{figure*}

With probability $1-W$, no incoherent event occurs, and the task performs approximately as without pure dephasing, with fidelity
$F_0$. With probability $W$, at least one event occurs, and the task falls back to the fidelity $F_{\rm inc}$ it retains after such an
event, its classical fallback. The task fidelity $F$, the gate fidelity for the CZ and the probability of a correct outcome given an
assigned one for the BSA, is then
\begin{equation}
F\simeq(1-W)\,F_0+W\,F_{\rm inc},
\label{eq:budget}
\end{equation}
which describes all our results (Fig.~\ref{fig:budget}). 
The \emph{fallback fidelity} $F_{\rm inc}$, obtained by fitting Eq.~\eqref{eq:budget} to the explicit calculations, is a property of the
task rather than of the emitter. For the CZ, $F_{\rm inc}\approx0.28$ at one and two layers, so an incoherent event almost always
spoils the gate. For the one-layer BSA, $F_{\rm inc}\approx0.5$, because incoherently scattered photons still often produce the right
detection pattern; beyond one layer its effective $F_{\rm inc}$ rises further, because such photons keep interfering in the later
meshes.

Solved for the radiative rate, the law gives hardware targets, because at fixed pulse width $W$ depends only on the ratio
$\gp/\gamma$. From $\gp/\gamma=0.1$, a CZ that beats linear optics needs the radiative rate raised about fivefold, and a CZ within
$0.01$ of ideal about thirtyfold.
Measured devices (Table~\ref{tab:devices}) make the gap concrete. The best near-transform-limited
waveguide-coupled dots reach $\gp/\Gamma\approx0.1$--$0.17$, five to ten times above the CZ threshold even for perfect waveguide coupling ($\beta=1$, so $\gamma=\Gamma$), and further above it for realistic $\beta$, and even the calculated
phonon-limited floor at $1.7$~K without Purcell enhancement, $\gp/\Gamma\approx0.02$, sits at the crossover. 

Electrical gating, which suppresses charge noise, gives near-transform-limited linewidths in bulk samples~\cite{Kuhlmann2015} and
brings waveguide-coupled dots close to the radiative limit~\cite{Thyrrestrup2018,Pedersen2020}, but at the modest Purcell factors of
waveguides they remain at $\gp/\Gamma\approx0.1$. Strong Purcell enhancement in a cavity has brought $\gp/\Gamma$ close to
zero~\cite{Liu2018}, so far at modest waveguide coupling, which is exactly the lever the budget law calls for.
To the extent that $\gp$ is set by the phonon and charge
environment rather than by the radiative rate, Purcell enhancement lowers $\gp/\gamma$ in proportion, and shortens the time slot
per node by the same factor. 
Inverse design of 
%topological 
photonic-crystal waveguides targets a fivefold increase of the chiral
Purcell factor~\cite{PhysRevA.106.033514}, which, from $\gp/\gamma=0.1$, is just short of what a one-layer CZ needs to beat linear optics
($\times5.5$) or a one-layer BSA to keep $90\%$ of its advantage ($\times5.7$), and about six times short of a CZ within $0.01$ of
ideal ($\times29$).

\begin{table}[t]
\caption{Measured pure dephasing of quantum dots in nanophotonic structures, in the convention of this work, in which the linewidth is
$\Gamma+\gp$ with $\Gamma$ the total decay rate, so $\gp/\Gamma=\Gamma_{\rm lw}/\Gamma-1$ (a reported $\Gamma_d$ with linewidth $\Gamma+2\Gamma_d$ gives $\gp=2\Gamma_d$). Our
model's rate into the guided mode is $\gamma=\beta\Gamma$, so $\gp/\gamma=(\gp/\Gamma)/\beta$. For comparison, a one-layer CZ beats linear optics
only for $\gp/\gamma\lesssim0.017$.}
\label{tab:devices}
\begin{ruledtabular}
\begin{tabular}{@{}lcccc@{}}
\cellbox{0.40\columnwidth}{Platform} & $1/\Gamma$ & $F_P$ & $\beta$ & $\gp/\Gamma$\\ \hline
\cellbox{0.40\columnwidth}{nanobeam, gated~\cite{Thyrrestrup2018}} & $182$~ps & $1.6$ & $0.51$ & $0.12\pm0.08$\footnotemark[1]\\
\cellbox{0.40\columnwidth}{\quad phonon floor, $1.7$~K (calc.)} &  &  &  & $\approx0.02$\\
\cellbox{0.40\columnwidth}{PhC waveguide, gated~\cite{Pedersen2020}} & $\approx0.35$~ns & --- & --- & $\le0.17$\footnotemark[2]\\
\cellbox{0.40\columnwidth}{H1 cavity + waveguide~\cite{Liu2018}} & $22.7$~ps & $42$ & $0.41$\footnotemark[3] & $\approx0$ ($\lesssim0.1$)\\
\cellbox{0.40\columnwidth}{waveguide, phase~\cite{Staunstrup2024,KozmaHughesLetter}} & --- & --- & --- & $\sim0.3$, $\sim2$\footnotemark[4]\\
\end{tabular}
\end{ruledtabular}
\footnotetext[1]{Resonant transmission; resonance fluorescence on the same dot gives $\approx0.28$.}
\footnotetext[2]{Upper bound, for the dots with measured lifetimes; $65\%$ of $79$ dots near transform-limited.}
\footnotetext[3]{Cavity-to-waveguide coupling.}
\footnotetext[4]{Inferred from the measured phase excursion~\cite{KozmaHughesLetter}.}
\end{table}

% ======================================================================
\section{Discussion}\label{sec:discussion}
% ======================================================================
Pure dephasing cannot be trained or filtered away. Training changes $F_0$ (the network's fidelity at $\gp=0$) and how often photons meet emitters, but not the
dilution by events without nonlinear interference; gating cannot separate incoherent light that arrives with the signal;
and depth multiplies the passages. What helps is to reduce the incoherent weight in hardware, through fewer emitter passages and a larger radiative rate. This gives two
design rules. Place emitters only where photons must meet when the task needs the nonlinearity only there (bypass, for gates),
and keep an emitter on every mode when the benefit of depth is distortion correction (measurements). We stress the scope of this statement. It holds for the architectures, tasks, and
training methods studied, and it rests on a mechanism, not on an exhaustive search; a scheme that avoids incoherent
events altogether, rather than processing them, would evade it.

% SOMETHIGN ON DETUNIGN BETWEEN EMITTERS
This distinguishes emitter pure dephasing from slower imperfections. Static differences between emitters, such as inhomogeneous
center frequencies, are fixed and measurable. They can in principle be compensated by training the network around the measured
detunings, or removed by tuning each emitter, although independent tuning of waveguide-coupled emitters has so far reached only two
or three emitters~\cite{Grim2019,PhysRevLett.131.033606,Hallett2026,Hallacy2025}. Detuning can even be a useful design parameter,
since the best BSA networks use opposite-sign detunings (Sec.~\ref{sec:bsa}). Slow spectral diffusion, frozen within a pulse but
varying between runs, acts as a random detuning outside the present model and calls for active stabilization. Pure dephasing, by
contrast, acts within each scattering event, so no fixed setting can anticipate it.

Within the budget law a network can improve in only three ways. It can raise $F_0$, but at one layer training directly under the
explicit fidelity gains at most $0.003$, and the higher optimum of the improved BSA search has lost its gated advantage by $\gp\approx0.01\gamma$, and nearly all of its ungated one by $0.02\gamma$
(Sec.~\ref{sec:bsa}).
It can lower $W$, which counts emitter passages
weighted by $\kappa(\gamma\st)\gp/\gamma$; shorter pulses lower $\kappa$, but below $\gamma\st\approx0.8$ the network-level $\pi$ disappears, so for Gaussian pulses the
nonlinearity cannot be separated from the incoherent weight, and fewer passages is the hardware lever already identified.
Or it can raise $F_{\rm inc}$, by making incoherently scattered photons either useful or removable. They remain partly useful for a
measurement, whose classical fallback is high, but not for a gate. Removing them after the fact needs a degree of freedom that
distinguishes them from the signal. Time does not, because they arrive with it [Fig.~\ref{fig:bsa}(b)]. Frequency does so only
partly. After a jump the photon is re-emitted with the shape $e_s(\tau)$ of Eq.~\eqref{eq:es}, whose spectrum is a Lorentzian of full
width $\Gamma+\gp\approx\gamma$ whatever the jump time, while the coherent signal keeps the pulse spectrum, of intensity full width
$1.665/\st$. 

An ideal band-pass filter that keeps $99\%$ of the signal therefore removes only $17\%$ of the incoherent light at
$\gamma\st=1$ and $32\%$ at $\gamma\st=2$. To first order this rescales $W$ by the ratio of the two transmissions, raising the tolerable
pure-dephasing rate by a factor of $1.2$ and $1.5$, respectively, at a $2\%$ cost in two-photon success probability; the removed
events become losses, which cost success probability rather than fidelity, as off-chip decay does (Sec.~\ref{sec:cz}). This is a
node-level estimate. The phonon sideband, in contrast, lies spectrally away from the signal and is filtered almost completely.
The phonon correlation time is short compared with the pulses, so the filtered sideband  acts as an additional off-chip
channel of rate $(1-\langle B\rangle^2)\Gamma$, which again costs success probability rather than fidelity. With
$\langle B\rangle^2\approx0.9$ at $4$~K, falling to $0.81$ at $9$~K and $0.64$ at $20$~K~\cite{PhysRevLett.118.253602}, this is at
low temperature smaller than the $\gamma_0=0.2\gamma$ example of Sec.~\ref{sec:cz}, which lowered $F$ by only $0.015$. The pure-dephasing jump itself leaves its record in the phonon environment, which
cannot be measured to herald it.

A counterexample would therefore need a nonlinearity that does not populate the emitter long
enough to dephase, or a node whose pure-dephasing events are heralded; neither is available to a two-level emitter
driven by Gaussian pulses through passive meshes. Engineered schemes that beat the passive two-emitter limit at
$\gp=0$~\cite{Yang2022,Pettersson2026} lie outside this setting, because they use optimized pulse shapes, active pulse trapping or many
passages through one emitter.

\begin{figure*}[t]
\centering\includegraphics{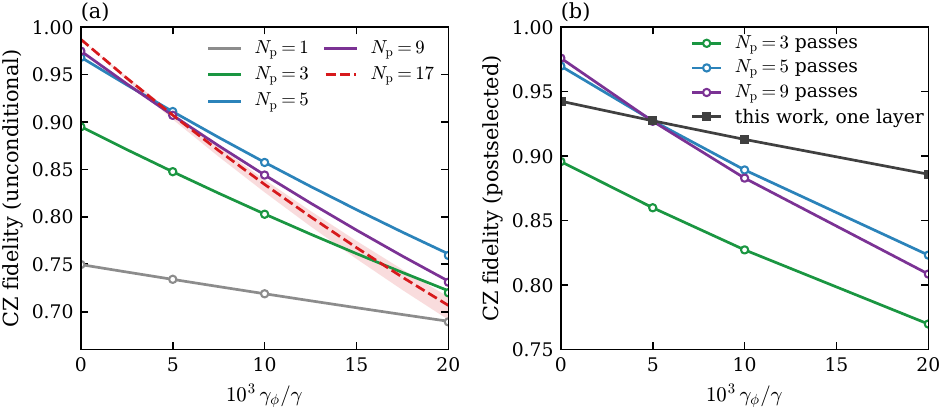}
\caption{Repeated scattering off one emitter with a temporal trap between passages~\cite{Pettersson2026}, under emitter pure
dephasing. $N_{\rm p}$ is the number of passages through the emitter ($N_{\rm p}=1$ is a single scattering), and each gate is re-optimized
at $\gp=0$. (a) Unconditional CZ fidelity, the definition of Ref.~\cite{Pettersson2026}, which is the Choi fidelity over all outcomes with
no postselection. Circles are explicit first-order results. Lines are the exact coherent sector plus the fraction of the incoherent weight
that returns as fidelity, taken from the explicit runs ($0.19$ at $N_{\rm p}=1$, falling to $0.05$ at $N_{\rm p}=9$; $0.05$ for
$N_{\rm p}=17$, dashed). The band ($N_{\rm p}=17$) runs from the exact lower bound, the coherent sector alone, up to a returned fraction of
$0.08$. More passages raise the ideal fidelity and steepen its loss. (b) Postselected fidelity, conditioned on one photon per qubit as
for the gates of this paper, against the trained one-layer CZ of this work ($\gamma\st=1$). The advantage of the trapped gate is gone by
$\gp\approx0.005\gamma$.}
\label{fig:pettersson}
\end{figure*}

We tested the strongest of them, repeated scattering off one chiral emitter with a temporal
harmonic trap between passages~\cite{Pettersson2026}, with the method of this paper (Fig.~\ref{fig:pettersson}). Re-optimizing the gate
with our maps reproduces its fidelities at $\gp=0$ ($0.968$ for $N_{\rm p}=5$ passages and $0.989$ for $N_{\rm p}=17$, against $\approx0.96$ and $0.992$; their $N$ is our $N_{\rm p}$),
with an optimal detuning that grows with $N_{\rm p}$.

With emitter pure dephasing, more passages raise the ideal fidelity but steepen its
loss. The detuning lowers the incoherent weight per passage, but not enough to offset the number of passages, and the incoherent
branches return a fraction of their weight that falls from $0.19$ at $N_{\rm p}=1$ to $0.05$ at $N_{\rm p}=9$. By $\gp\approx0.005\gamma$, passages
beyond five no longer help, and staying within $0.01$ of the ideal fidelity requires $\gp\approx10^{-3}\gamma$ or less for $N_{\rm p}\ge5$,
against $3.3\times10^{-3}\gamma$ for the one-layer CZ.

Under the postselected fidelity used for our gates, the advantage of the trapped
gate is gone by $\gp\approx0.005\gamma$ and the passive one-layer CZ is better above it [Fig.~\ref{fig:pettersson}(b)], although the trapped
gate keeps a success probability above $0.95$ up to $\gp=0.01\gamma$. For $N_{\rm p}\le9$ these are explicit first-order results (probability sum rules within
$1\%$ up to $\gp=0.01\gamma$ and $2\%$ at $0.02\gamma$ (Eq.~(\ref{eq:probSumRule}))); for $N_{\rm p}=17$ the coherent sector gives an exact lower bound at all orders. Repeated scattering therefore does not escape the
pure-dephasing budget; it buys a higher ideal fidelity with a stronger sensitivity to $\gp$.

Several extensions follow naturally. Networks with three or more photons, strong pure dephasing in deep networks, where first
order no longer suffices, and the time-bin architecture of Ref.~\cite{QPNN2026}, in which a single emitter is reused through a delay
loop, all require the incoherent sector to all orders. Matrix-product-state
methods~\cite{PhysRevLett.116.093601,PhysRevResearch.3.023030,Yanagimoto2021,ArranzRegidor2026_qwaveMPS,Matias_2026} are well suited to these
problems, because they treat many photons and time-delayed feedback within a controlled truncation;
the all-orders calculation of
Appendix~\ref{app:mps} is a first step in this direction. Our weak-excitation, pulsed
setting also avoids the drive-dependent phonon effects, excitation-induced dephasing and phonon-assisted excitation, that dominate
under a strong classical control, as in continuous-wave multicolor chiral nonlinear optics~\cite{Dufresne2026a,Dufresne2026b};
these call for Floquet-consistent, phonon-aware dissipation~\cite{AkbariHughes2026,Crowder2026} and matter mainly for strongly
Purcell-enhanced emitters, whose dressed splittings reach the phonon band. A non-Markovian treatment of the
phonon bath~\cite{Strathearn2018EfficientOperators,PhysRevResearch.3.023168,PhysRevLett.128.167403,Crowder2026} would extend the
emitter model beyond the zero-phonon line, including the sideband and phonon dressing that enter here only through the
Franck--Condon factor.

\begin{acknowledgments}

This work was supported by the Natural Sciences and Engineering Research Council of Canada (NSERC) (Discovery Grant and Quantum Alliance); the Canada Foundation for Innovation (CFI); and Queen's University, Canada.
We thank I.~Boras Vazquez for clarifying the parameters and conventions of Ref.~\cite{QPNN2026}.

\end{acknowledgments}

\section*{Data availability}
The data and code that support the findings of this article are openly available at \url{https://github.com/MatthewKoz/QPNN_Codes}. 
% They include the
% specification and reference values of an independent matrix-product-state check of propagation through a second emitter layer.
They include the matrix-product-state calculations of Appendix~\ref{app:mps}.

%\clearpage
%\newpage

\appendix

\section{The Fock-state master equation}\label{app:me}
For an $N$-photon Fock pulse in the mode $f(t)$, the emitter obeys a hierarchy of generalized density operators $\rho_{m,n}$,
$m,n=0\ldots N$,
\begin{equation}
\begin{split}
\dot\rho_{m,n}={}&\mathcal L\rho_{m,n}+\sqrt m\,f(t)[\rho_{m-1,n},L^\dagger]\\
&+\sqrt n\,f^*(t)[L,\rho_{m,n-1}],
\end{split}
\end{equation}
with the coupling operator $L=-i\sqrt\gamma\,\sigma^-$ and
\begin{equation}
\mathcal L\rho=-i[\Delta\sigma^+\sigma^-,\rho]+\mathcal D[L]\rho+\gamma_0\mathcal D[\sigma^-]\rho+\gp\mathcal D[\sigma^+\sigma^-]\rho,
\end{equation}
where $\mathcal D[X]\rho=X\rho X^\dagger-\tfrac12\{X^\dagger X,\rho\}$, as in the End Matter of Ref.~\cite{KozmaHughesLetter}. The hierarchy involves
no factorization and no restriction on $\gp$, and serves three purposes here. It validates $t_1$ and $t_2$ ($N\le2$;
Table~\ref{tab:nodeval}), it gives the time-resolved incoherent densities used for gating, and it provides an independent value of
the fraction of the incoherent one-photon density in the mode $g$,
\begin{equation}
\chi_g=\frac{\langle g|\rho^{(1)}_{\rm inc}|g\rangle}{\mathrm{Tr}\,\rho^{(1)}_{\rm inc}},
\end{equation}
against which the jump kernel of Appendix~\ref{app:jump} agrees to $1\%$.

\begin{table}[th]
\caption{Validation of the node.}\label{tab:nodeval}
\begin{ruledtabular}
\begin{tabular}{@{}lc@{}}
\cellbox{0.66\columnwidth}{quantity, reference} & largest deviation\\ \hline
\cellbox{0.66\columnwidth}{$t_1$, closed form vs.\ grid} & $2.5\times10^{-5}$\\
\cellbox{0.66\columnwidth}{$t_2$ at $\gp=0$, vs.\ frequency-domain scattering theory~\cite{PhysRevA.82.063821}} & $2\times10^{-5}$\\
\cellbox{0.66\columnwidth}{$t_2$ at $\gp>0$, vs.\ Fock-state master equation} & $1.7\times10^{-4}$\\
\cellbox{0.66\columnwidth}{three-photon solver, $P_3$ at $\gp=0$ (exact $1$)} & $7\times10^{-5}$\\
\end{tabular}
\end{ruledtabular}
\end{table}

\begin{table*}[t]
\caption{The three-photon node in the coherent sector, $\Delta=0$. $t_1$, $t_2$ and $t_3$ are the mode-projected amplitudes
[Eqs.~\eqref{eq:t1} and \eqref{eq:t2}, and $t_N$ in Sec.~\ref{sec:node}], and $R_3=t_3/t_1^3$, which is $-1$ for an ideal Kerr node
($t_1=1$, $t_2=t_3=-1$). For the three-photon output, $p_0$ is the probability that no photon is in $g$, $n_1$ the fraction of the
one-photon density in its dominant natural mode, and $n_g$ the fraction in $g$. $99\%$ of the one-photon density lies in $4$ natural
modes at $\gamma\st=1$ and in $6$ at $\gamma\st=2$.}
\label{tab:three}
\begin{ruledtabular}
\begin{tabular}{ccccccccc}
$\gamma\st$ & $\gp/\gamma$ & $t_1$ & $t_2$ & $t_3$ & $R_3$ & $p_0$ (\%) & $n_1$ (\%) & $n_g$ (\%)\\
\hline
$1$ & $0$ & $1.000$ & $-0.178$ & $+0.0029$ & $+0.003$ & $76$ & $92$ & $9.1$ \\
$1$ & $0.05$ & $0.948$ & $-0.153$ & $-0.0026$ & $-0.003$ & $73$ & $93$ & $8.4$ \\
$1$ & $0.1$ & $0.900$ & $-0.128$ & $-0.0078$ & $-0.011$ & $70$ & $93$ & $7.7$ \\
$1$ & $0.2$ & $0.815$ & $-0.081$ & $-0.0170$ & $-0.031$ & $64$ & $93$ & $6.2$ \\
$1$ & $0.5$ & $0.633$ & $+0.035$ & $-0.0309$ & $-0.122$ & $49$ & $93$ & $2.5$ \\
$2$ & $0$ & $1.000$ & $-0.464$ & $+0.0439$ & $+0.044$ & $73$ & $74$ & $10.6$ \\
$2$ & $0.05$ & $0.927$ & $-0.442$ & $+0.0518$ & $+0.065$ & $65$ & $74$ & $10.6$ \\
$2$ & $0.1$ & $0.861$ & $-0.419$ & $+0.0570$ & $+0.089$ & $58$ & $75$ & $10.6$ \\
$2$ & $0.2$ & $0.743$ & $-0.370$ & $+0.0604$ & $+0.147$ & $48$ & $76$ & $10.6$ \\
$2$ & $0.5$ & $0.490$ & $-0.216$ & $+0.0281$ & $+0.239$ & $29$ & $78$ & $9.0$ \\
\end{tabular}
\end{ruledtabular}
\end{table*}

\section{Closed-form node and validation}\label{app:node}
The node amplitudes are defined in Eqs.~\eqref{eq:Tmap}--\eqref{eq:R}, with $\zeta$ from Eq.~\eqref{eq:zeta}. For a Gaussian pulse of
amplitude width $\st$,
\begin{equation}
t_1^2=1-\sqrt\pi\,\frac{\gamma(\gamma_0+\gp)\,\st}{a}\,\mathrm{Re}\,w\big(\st(\Delta+ia)\big),
\end{equation}
where $a=(\gamma+\gamma_0+\gp)/2$
and $w$ is the Faddeeva function [$w(ix)=\mathrm{erfcx}(x)$ at $\Delta=0$]; this agrees with the grid to $10^{-5}$. The pair amplitude $t_2$, Eq.~\eqref{eq:t2}, likewise reduces
to Faddeeva functions. 

\textit{Three-photon node.} By the equivalence of Appendix~\ref{app:equiv}, the coherent three-photon output with pure dephasing
equals that of an emitter with off-chip decay \mbox{$\gamma_0\rightarrow \gamma_0 + \gp$} and no pure dephasing, so it follows from a pure-state calculation. We
generate the incoming three-photon Fock pulse with a virtual cavity that starts with three photons and has the time-dependent coupling
\begin{equation}
g_f(\tau)=\frac{f^*(\tau)}{\bigl[1-\int_{-\infty}^{\tau}ds\,|f(s)|^2\bigr]^{1/2}},
\label{eq:gv}
\end{equation}
which makes it emit exactly the pulse $f$, and cascade it unidirectionally into the emitter~\cite{Kiilerich2019}; Fock-state pulses
and cascaded input--output descriptions are treated in
Refs.~\cite{Gheri1998,BaragiolaCombes2017,Combes2017TheNetworks,p694-46xh,sofia2025}. The waveguide problem then reduces to the
virtual-cavity photon number and the emitter state, evolved with the non-Hermitian effective Hamiltonian between photon detections,
which gives the coherent three-photon output $f^{(3)}(\tau_1,\tau_2,\tau_3)$ exactly. From it we obtain
\begin{equation}
t_3=(3!)^{-1/2}\langle g^{\otimes3}|f^{(3)}\rangle,
\end{equation}
the distribution of the number of photons in $g$, and the natural modes of the
output's one-photon density, that is, the eigenvectors of $\rho^{(1)}(\tau,\tau')$.

Table~\ref{tab:three} lists the results. No pulse width or pure-dephasing rate gives a three-photon $\pi$. $|t_3|$ never exceeds
$0.06$, and at $\gamma\st=1$ it changes sign as $\gp$ grows, while $t_2$ stays negative everywhere except at $\gamma\st=1$,
$\gp=0.5\gamma$, where the network-level $\pi$ for pairs closes as well. The three-photon output stays nearly single-mode at every
rate, with $74$--$93\%$ of its one-photon density in the dominant natural mode, but only $2.5$--$10.6\%$ of that density lies in $g$.
At $\gamma\st=1$ this fraction falls steadily with $\gp$, from $9.1\%$ to $2.5\%$, while at $\gamma\st=2$ it stays near $10.6\%$. The
probability $p_0$ that no photon of the coherent output lands in $g$ falls with $\gp$, from $76\%$ to $49\%$ at $\gamma\st=1$ and
from $73\%$ to $29\%$ at $\gamma\st=2$.

% The three-photon node uses the same equivalence and a virtual-cavity solver~\cite{Kiilerich2019}; Fock-state pulses and
% cascaded input--output descriptions are treated in
% Refs.~\cite{Gheri1998,BaragiolaCombes2017,Combes2017TheNetworks,p694-46xh,sofia2025}.

\section{Temporal channels, including bypass}\label{app:channels}
Two photons in the same mode, with symmetric amplitude $A(\tau_1,\tau_2)$, leave a node with the amplitude
\begin{equation}
A\mapsto(T\otimes T)A+\mathcal B[A],
\end{equation}
where $\mathcal B$ is the bound-state term of Eq.~\eqref{eq:fp}, extended linearly to pairs with distinct envelopes $f_1$ and $f_2$:
\begin{equation}
\begin{split}
\mathcal B[f_1\otimes f_2&+f_2\otimes f_1](\tau_1,\tau_2)\\
&=2\gamma\,e^{-\zeta|\tau_2-\tau_1|}\,C^{(1)}_1(\tau_{\min})\,C^{(1)}_2(\tau_{\min}),
\end{split}
\end{equation}
with the single-photon emitter coherences, Eq.~\eqref{eq:C} for each envelope,
\begin{equation}
C^{(1)}_k(\tau)=-i\sqrt\gamma\int_{-\infty}^{\tau} ds\,e^{-\zeta(\tau-s)}f_k(s).
\label{eq:C1}
\end{equation}

Photons in different modes see $T\otimes T$. Starting from $f\otimes f$, the network closes on $2^L$ temporal functions for $L$ nonlinear
layers, and the meshes act only on spatial labels; probabilities follow from the Gram matrix of these functions. A bypassed mode
carries a lossless, dispersion-matched element $T_0$, Eq.~\eqref{eq:Tmap} with $\gamma_0=\gp=0$ (a ring resonator of loaded linewidth
$\gamma$), which keeps the single-photon shape of emitter modes without nonlinearity or pure dephasing.

\section{The first-order jump expansion}\label{app:jump}
\textit{Unraveling.} Pure dephasing is unraveled into jumps with operator $\sqrt\gp\,\sigma^+\sigma^-$. The no-jump evolution is the
coherent sector, exact to all orders in $\gp$. A single jump at emitter $k$ and time $s$ leaves a \emph{pure} two-photon state; the records
$(k,s)$ are orthogonal, so the branches add in probability.

\textit{Kernels.} For one photon in an arbitrary state $u$ arriving at the emitter, the jump branch is rank one,
\begin{equation}
J_{1,s}[u](\tau)=\sqrt\gp\,C_u(s)\,e_s(\tau),
\label{eq:J1}
\end{equation}
the product of the emitter coherence at the jump time,
\begin{equation}
C_u(s)=-i\sqrt\gamma\int_{-\infty}^s ds'\,e^{-\zeta(s-s')}u(s'),
\end{equation}
and the shape of the photon re-emitted after the jump,
\begin{equation}
e_s(\tau)=-i\sqrt\gamma\,e^{-\zeta(\tau-s)}\,\theta(\tau-s),
\label{eq:es}
\end{equation}
with $\theta$ the unit step function.
For a pair in an arbitrary symmetric amplitude, a Takagi decomposition, the factorization of a symmetric two-photon amplitude into
products of single-photon modes with weights $\lambda_k\ge0$,
\begin{equation}
A=\sum_k\lambda_k\,\phi_k\otimes\phi_k
\end{equation}
reduces the problem to Fock pulses in the modes $\phi_k$, each solved with the virtual-cavity solver with the jump inserted; the sum
over $k$ is linear.

\textit{From branches to figures of merit.}
Each branch $r$ (no jump, $r=0$, or a jump at $(k,s)$) is propagated exactly through the
remaining nodes and meshes. For a gate, the jump record is common to all logical inputs $x$, so each branch is a pure Choi state (the output of the gate acting on one half of a maximally entangled state of the four logical
inputs and a reference) with output $\Phi_{x,r}$, and
\begin{equation}
F=\frac{\sum_r|n_r|^2}{4\sum_r d_r},\qquad P=\tfrac14\sum_r d_r,
\end{equation}
with
\begin{align}
n_r&=\sum_x(\mathrm{CZ})_{xx}\sqrt2\,\langle x;g\otimes g|\Phi_{x,r}\rangle,\\
d_r&=\sum_{x,y}\langle\Phi_{x,r}|\Pi_y|\Phi_{x,r}\rangle,
\end{align}
where $\Pi_y$ projects on the logical detection pattern $y$ and $P$ is the success probability. For the BSA, the outcome densities add
over branches, $p(o,\tau_i,\tau_j)=\sum_r p_r(o,\tau_i,\tau_j)$.

\textit{Discretization.} Amplitudes are sampled on a uniform grid of $n$ points. The jump is placed at the midpoint of a time step (emission sampled after $s+dt/2$, $C_u$ at the midpoint);
the pair jump branch converges as $dt$, so its extrapolation is first order. The probability sum rule measures the truncation, 
which is
\begin{equation}
1-\sum_{\rm outcomes}p\simeq W^2/2 \label{eq:probSumRule},
\end{equation}
the probability of two or more jumps, plus a small time-grid error linear in $W$ (about $0.02W$ at $n=240$)
[Fig.~\ref{fig:method}(b)]; we use the method for $W\lesssim0.2$.

\textit{An exact identity.} In the network $|1,1\rangle\to$ beam splitter $\to$ one emitter per arm $\to$ beam splitter, both photons are always in
the same arm before the emitters, vacuum is unaffected by pure dephasing, and the coherence between the arms therefore keeps only the
coherent amplitude $f'$. The bunching probability after the second beam splitter is then
\begin{equation}
P(2,0)+P(0,2)=\tfrac14\iint\big[G^{(2)}-|f'|^2\big]=\tfrac12(1-P_2),
\end{equation}
exact to all orders, with $P_2$ from Eq.~\eqref{eq:P2}; the explicit method reproduces it to within its first-order truncation
[Fig.~\ref{fig:method}(a)].

\section{Training}\label{app:training}
Training means numerically optimizing the linear meshes to maximize a figure of merit, at fixed emitter and pulse parameters. Each mesh
is a general unitary $U=e^{iH}$, with $H$ Hermitian, which has $16$ real parameters for a $4\times4$ mesh (CZ) and $36$ for a $6\times6$ mesh
(BSA). Physically, a mesh is a programmable interferometer built from Mach--Zehnder interferometers~\cite{Reck1994,Clements2016}, and
every unitary in this parametrization corresponds to a setting of its phases. We minimize the loss $1-F$ for the CZ and $1-F\eta$ for the
BSA, adding a quadratic penalty $50\max(0,0.5-P)^2$ when a minimum success probability is imposed, with the L-BFGS quasi-Newton method and
exact gradients from automatic differentiation. 

Each training starts from six random unitaries and from a physically motivated seed,
the passive two-emitter gate of Ref.~\cite{Nysteen2017} for the CZ and, for deeper networks, the best shallower network embedded with
identity meshes; the best result is kept.  
The pulse width and the detunings are not trained continuously but scanned on grids. The outcome assignment of the BSA, which is
discrete, is either fixed in advance (the computational-basis assignment and several random ones, as in Ref.~\cite{QPNN2026}) or
updated self-consistently, alternating mesh training with reassigning each outcome to the Bell state it reports most often; the
second reaches higher optima (Sec.~\ref{sec:bsa}). The optimization is therefore not exhaustive,
and trained fidelities are lower bounds on what is achievable. Seeds
must carry their own outcome assignment and detunings; otherwise layouts that contain a known optimum as a sub-network are found far
below it, because the gradient-based optimizer cannot change these discrete or grid parameters.

With one nonlinear layer, the explicit fidelity of Sec.~\ref{sec:method} can itself serve as the loss. The first mesh only sets which
modes the photons occupy at the nodes, and the second only mixes spatial labels afterwards, so the temporal functions of every branch,
with or without a jump, are the same for all mesh settings. Their overlaps are computed once, and the fidelity is then a simple
algebraic function of the matrix elements of the meshes, cheap to evaluate and to differentiate. Retraining under it, from the previous
optima, the passive seed and random starts, gains at most $0.003$ ($0$--$0.0009$ at $\gamma\st=1$ and $0$--$0.0028$ at $\gamma\st=2$, for
$\gp\le0.05\gamma$), and leaves the crossover and the tolerance essentially unchanged. The one-layer thresholds are therefore not
artifacts of approximate training. Beyond one layer the number of branch functions grows with every layer and jump time, so we train
under the cheaper approximations of Sec.~\ref{sec:method} and evaluate the trained networks explicitly.

\section{BSA definitions and gate windows}\label{app:bsa}
Following Ref.~\cite{QPNN2026}, each Bell state $b$ is sent separately; detectors are ideal click detectors; an outcome $o$ is a
coincidence on two distinct detectors [$M(M-1)/2$ outcomes, $15$ for $M=6$]; and each Bell state is assigned a set $A_b$ of outcomes,
with $A=\bigcup_bA_b$. With $P(o|b)$ the probability of outcome $o$ for input $b$,
\begin{equation}
\eta=\frac14\sum_b\sum_{o\in A}P(o|b),\qquad F=\frac{\sum_b\sum_{o\in A_b}P(o|b)}{\sum_b\sum_{o\in A}P(o|b)},
\end{equation}
so that $\eta$ is the probability that an assigned outcome fires, $F$ the probability that the announced state is correct given an
assigned outcome, and
\begin{equation}
F\eta=\frac14\sum_b\sum_{o\in A_b}P(o|b)
\end{equation}
the correct-outcome probability, which is the training objective. 

A gate of level $c$ keeps, for each assigned outcome, the region of
the two detection times
\begin{equation}
\mathcal G_o=\{(\tau_i,\tau_j):\ p_{\rm corr}(o,\tau_i,\tau_j)\ge c\,\max p_{\rm corr}(o,\cdot,\cdot)\},
\end{equation}
where $p_{\rm corr}$ is the density of the correct outcome; probabilities are then integrated over $\mathcal G_o$ only.
Reference~\cite{QPNN2026} instead draws the gate contour at a fraction $a$ of the largest amplitude over all outcomes. Since the
density is the squared amplitude, this corresponds to $c=a^2$ relative to a global rather than a per-outcome maximum, and is
stricter for the weaker outcomes.

\section{Why the classical-routing model fails}\label{app:modelC}
The classical-routing model of Sec.~\ref{sec:method} keeps the incoherent photons but treats them as having no overlap with the
target, $b=0$, and routes them classically through later meshes. The first assumption fails for gates, because a jump branch is coherent across logical inputs and keeps about half its
weight in $g$, so the one-layer CZ crossover is $0.012\gamma$ in the classical-routing model against $0.017\gamma$ explicitly. The second fails at depth, because the
photon still propagates coherently after the jump, so two-layer losses are overestimated by about a factor of two. For the one-layer BSA,
where neither assumption matters, the classical-routing model and the explicit calculation agree to $0.003$.

\section{The equivalence of pure dephasing and off-chip decay}\label{app:equiv}
With $\mathcal D[L]\rho=L\rho L^\dagger-\tfrac12\{L^\dagger L,\rho\}$ and $(\sigma^+\sigma^-)^2=\sigma^+\sigma^-$, the two Lindblad terms read
\begin{align}
\gamma_0\mathcal D[\sigma^-]\rho&=\gamma_0\,\sigma^-\rho\,\sigma^+-\tfrac12\gamma_0\{\sigma^+\sigma^-,\rho\},\\
\gp\mathcal D[\sigma^+\sigma^-]\rho&=\gp\,\sigma^+\sigma^-\rho\,\sigma^+\sigma^--\tfrac12\gp\{\sigma^+\sigma^-,\rho\},
\end{align}
so their non-Hermitian parts are identical. The coherent block of the generalized density operator has the form
$\rho_c=|\psi\rangle\langle0,g|$, with the photon vacuum and the emitter ground state in the bra. Since $\langle g|\sigma^+=0$,
\begin{equation}
\rho_c\,\sigma^+=0\quad\Rightarrow\quad\sigma^-\rho_c\,\sigma^+=\sigma^+\sigma^-\rho_c\,\sigma^+\sigma^-=0,
\end{equation}
and $\{\sigma^+\sigma^-,\rho_c\}=\sigma^+\sigma^-\rho_c$. 

Both channels therefore enter the coherent block only through
\begin{equation}
\dot\rho_c=\mathcal L_{\rm wg}\,\rho_c-\tfrac12(\gamma_0+\gp)\,\sigma^+\sigma^-\rho_c,
\end{equation}
where $\mathcal L_{\rm wg}$ contains the Hamiltonian, the coupling to the waveguide and the radiative decay $\gamma$. The coherent block obeys the
same equation for $\gamma_0\to\gamma_0+\gp$, for any photon number, which proves the equivalence. The two channels
differ only in the incoherent remainder, which off-chip decay removes from the waveguide and pure dephasing returns to it. Numerically, the
explicit network code gives $F=0.94038$ both for $\gamma_0=0.02\gamma$ without pure dephasing and for $\gp=0.02\gamma$ with the jump branches
removed.

\section{Locally Purified Density Operator Matrix Product States}\label{app:mps}
To verify the approximation of truncating the jump record to first order in the numerical methods used in this paper, we have benchmarked some of the results against an open system simulation using matrix product states (MPS) that models to all orders in $\gp$ (converged in the time step; the total number of jumps is unrestricted).

Our MPS method models the system using a collision model of waveguide quantum optics~\cite{PhysRevLett.116.093601,ArranzRegidor2026_qwaveMPS}. While certain works extend this closed system to an open system via vectorization of local density matrices~\cite{Matias_2026}, we have instead used a locally purified density operators (LPDO) approach because of the relatively low entanglement resulting in this chiral system and a reduction in memory for the time bins needed for the ancilla space compared with the $d^2$-dimensional local space of a vectorized density matrix, for local dimension $d$~\cite{Verstraete2004,Cuevas2013,Ciccarello2022,Werner2016}.

\textit{Closed system time evolution.} The MPS method is implemented using a collision quantum optics model, with a cascaded time evolution of the photonic modes through the linear and nonlinear layers. For each nonlinear layer the evolution of the nonlinear systems and the photonic modes are given by
\begin{align}
    H = H_{\rm TLS} + H_{\rm WG} + H_{\rm I},
\end{align}
which includes contributions from the nonlinear layers (TLSs) in $H_{\rm TLS}$, the waveguide in $H_{\rm WG}$, and their interactions in $H_{\rm I}$. The nonlinear layer Hamiltonian is given by the sum of the nonlinear emitters,
\begin{align}
    H_{\rm TLS}= \sum_{\mu=1}^M \omega_{0,\mu} \sigma^+_\mu \sigma^-_\mu,
\end{align}
with each one occupying one of the $M$ channels and the possibility of different resonant frequencies, $\omega_{0,\mu}$.

The free-field Hamiltonian inside the waveguide is given by
\begin{align}
    H_{\rm WG} = \sum_{\mu=1}^M \int_{-\infty}^\infty d\omega\, \omega\, b_\mu^\dag(\omega) b_\mu(\omega),
\end{align}
where \mbox{$\mu$} denotes the various propagating channels of the circuit, each of which supports only forward-propagating modes. $b_\mu(\omega)$ is a field operator for the photons in the waveguide in channel $\mu$, satisfying the usual bosonic commutation relation \mbox{$[b_\mu(\omega), b_{\mu'}^\dag(\omega')] = \delta_{\mu,\mu'}\delta(\omega - \omega')$}. For convenience, the bounds of the integral have been extended beyond the bandwidth of interest, to infinitely above and below the resonant frequency, to employ the first Markov approximation \cite{gardiner_zoller_2010}.

Lastly, the interaction Hamiltonian within the rotating wave approximation is given by
\begin{align}
    H_{\rm I} = &\sum_{\mu=1}^M \int_{-\infty}^\infty d\omega \left(g_\mu(\omega)\sigma^+_\mu b_\mu(\omega) + \hc\right),
\end{align}
where $g_\mu(\omega)$ is the coupling strength between the TLS and the light mode of frequency $\omega$ propagating in channel $\mu$. By transforming to the interaction picture in a frame rotating at the carrier frequency $\omega_c$, with emitter detunings $\Delta_\mu \equiv \omega_{0,\mu}-\omega_c$ (zero except where stated; the two-layer BSA uses $\Delta=0.5\gamma$ in its first layer), we can simplify the Hamiltonian to 
\begin{align}
H &= \sum_{\mu=1}^M\Big[\Delta_\mu\sigma^+_\mu\sigma^-_\mu \nonumber \\
&+ \int_{-\infty}^\infty d\omega\,g_\mu(\omega)
\big(\sigma^+_\mu b_\mu(\omega)\,e^{-i(\omega-\omega_c)t}+\mathrm{H.c.}\big)\Big].
\end{align}

Defining the TLS decay rate as \mbox{$\gamma_\mu(\omega) = 2\pi g_\mu^2(\omega)$}, and approximating this decay rate to be constant (over the frequency bandwidth of interest; here $\gamma_\mu=\gamma$ for all emitters), with the time-domain field operators \mbox{$b_\mu(t)=(2\pi)^{-1/2}\int d\omega\,b_\mu(\omega)\,e^{-i(\omega-\omega_c)t}$} we can express the Hamiltonian as
\begin{align}
   H = \sum_{\mu=1}^M \Big[\Delta_\mu\sigma^+_\mu\sigma^-_\mu+\sqrt{\gamma_\mu}\big(\sigma^+_\mu b_\mu(t) + \hc\big)\Big],
\end{align}
where $b_\mu(t)$ satisfy the time domain bosonic commutation relation \mbox{$[b_\mu(t), b_{\mu'}^\dag(t')] = \delta_{\mu,\mu'}\delta(t - t')$}. 

The MPS basis is defined using time-bin noise operators, \mbox{$\Delta B_\mu(t_k)$}, which are related to the waveguide field bosonic operators by
\begin{align}
    \Delta B_\mu(t_k) = \int_{t_k}^{t_{k+1}} dt' b_\mu(t'),
\end{align}
which satisfy the bosonic commutation relation \mbox{$[\Delta B_\mu(t_k), \Delta B_{\mu'}^\dag(t_{k'})] = \Delta t \delta_{k,k'}\delta_{\mu, \mu'}$}, where \mbox{$\Delta t$} is the time increment of the simulation such that \mbox{$t_{k+1}-t_k=\Delta t$}. The eigenstates of the number operator, \mbox{$\Delta B_\mu^\dag(t_k) \Delta B_\mu(t_k)$}, define the basis at each time bin $k$. Using this formalism and a Trotter decomposition, the time evolution of the TLS and the incident time bin to the given nonlinear layer, $l$, can be approximated for small $\Delta t$ to be
\begin{align}
    U^{(l)}_{\rm nlin}(t_{k+1}, t_k) ={}& \prod_{\mu=1}^M\exp\Big[-i\Delta_\mu\sigma^+_\mu\sigma^-_\mu\,\Delta t \nonumber\\
    &\qquad-i\sqrt{\gamma_\mu}\,\big(\sigma^+_\mu \Delta B_\mu(t_k) + \hc\big)\Big].
\end{align}

Since the light propagates in a single direction, the time evolution of the entire network over a single time step can be executed by iteratively interacting the incident time bin with a given layer to determine the output time bin, which then interacts as the input of the subsequent layer. The linear layers are passive and act only on the photon index of the bin, 
transforming the bin operators by the mesh unitary $U_l$ of Fig.~\ref{fig:schematic}, $\Delta B_\mu(t_k)\rightarrow\sum_\nu (U_l)_{\mu\nu}\Delta B_\nu(t_k)$; we denote this operation $U^{(l)}_{\rm lin}$, with $l=1,\dots,L+1$, so that mesh $l+1$ follows nonlinear layer $l$.
% transforming the bin operators by the mesh unitary that follows nonlinear layer $l$ ($U_{l+1}$ in Fig.~\ref{fig:schematic}), $\Delta B_\mu(t_k)\rightarrow\sum_\nu (U^{(l+1)}_{\rm lin})_{\mu\nu}\Delta B_\nu(t_k)$; we denote this operation $U^{(l)}_{\rm lin}$, with $l=0,\dots,L$. 
With this, the entire network evolves from one time to the next via the ordered product
\begin{align}
    U_{\rm network}(t_{k+1},t_k) = U^{(L+1)}_{\rm lin}U^{(L)}_{\rm nlin}\cdots U^{(2)}_{\rm lin}U^{(1)}_{\rm nlin}\,U^{(1)}_{\rm lin},
\end{align}
with linear layers at both the start and end of the network, and the rightmost factor acting first.

\textit{Matrix product state factorization.} Using this time-discrete basis with the MPS ansatz, we express our total system state as
\begin{align}
    \ket{\psi} = \sum_{i_1,\dots i_m} \prod_{k=1}^m \left(A_k^{(i_k)}\right) \ket{i_1,i_2,\dots,i_m},
\end{align}
where, for fixed physical index $i_k$, $A_k^{(i_k)}$ is a \mbox{$\chi_{k-1}\times\chi_k$} matrix with $\chi_0=\chi_m=1$---so that the product is a scalar---and $m$ is the total number of sites (emitter layers plus time bins). By convention, we choose $i_1,\dots,i_L$ to label the $L$ emitter layers, each a site of local dimension $2^M$ (a tensor product of the local TLS Hilbert spaces for each of the $M$ channels), with the time evolution resulting in the incident time bins being swapped to the left of these layers as they are scattered through the network. The linear layers do not provide quantum degrees of freedom, and as such have no contribution to the overall state and act as simple unitaries on the incident time bins before/after time evolution with a nonlinear layer.

For each channel, an incident Fock state can be expressed by discretizing it to express it in the time bin basis, and then factorizing the state into a matrix product state so that it can be numerically represented. The discussion for the explicit construction of these states using methods from Ref.~\cite{Crosswhite2008} are presented in other works that use this model for closed system MPS simulations~\cite{Kozma2026_pulsedScattering,p694-46xh} and also discuss the factorization of general $N$ photon states in MPS. Using the Kronecker product over the local MPS matrices for the quantum light state for each channel we can determine the matrices for the matrix product state expressing the quantum states over all $M$ independent channels.

\begin{figure*}[t]
 \centering\includegraphics{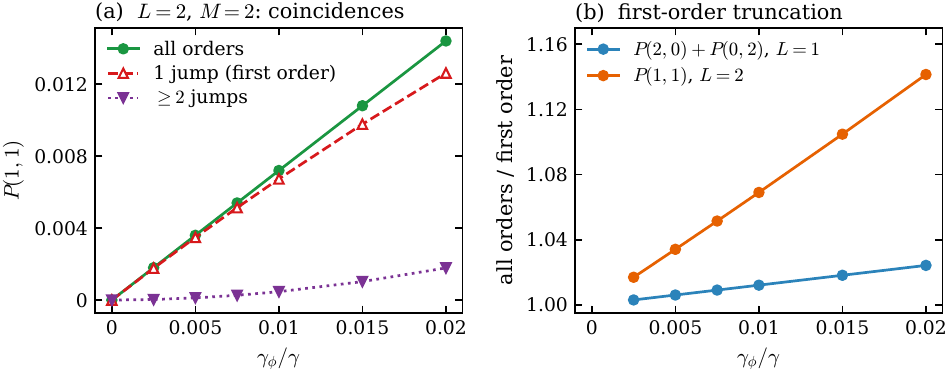}
\caption{All-orders MPS check of the first-order truncation for two-channel test circuits ($M=2$, $\Delta=0$, $\gamma\st=2$), with one Gaussian photon incident in each channel and 50:50 beam splitters before, between and after the emitter layers. (a) Coincidence probability $P(1,1)$ for $L=2$, which vanishes at $\gp=0$: all orders, first order (one jump), and the contribution of two or more jumps. (b) Ratio of the all-orders to the first-order values, for $P(1,1)$ at $L=2$ and for the bunching $P(2,0)+P(0,2)$ at $L=1$. The larger ratio at $L=2$ reflects the efficiency with which two-jump branches produce coincidences, not a large two-jump probability (see text).
}
\label{fig:mps_metrics}
%\end{figure*}
%\begin{figure*}[t]
\vspace{0.4cm} \centering\includegraphics{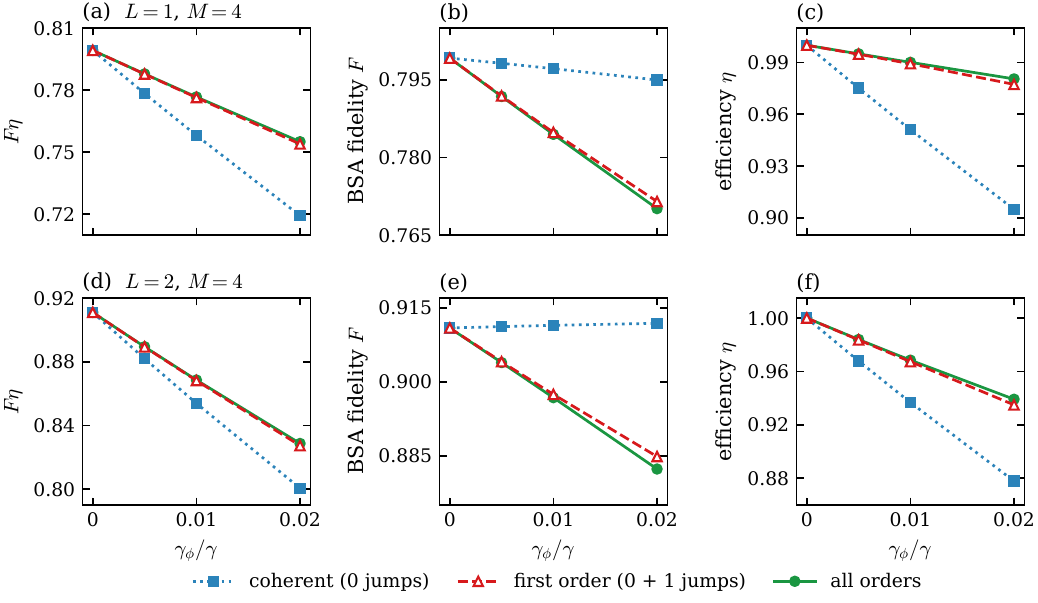}
\caption{All-orders MPS check of the BSA ($M=4$, $\gamma\st=2$) with one nonlinear layer, $\Delta=0$ (a)--(c), and two nonlinear layers, with detunings $0.5\gamma$ and $0$ (d)--(f). (a),(d) Correct-outcome probability $F\eta$, (b),(e) fidelity $F$, and (c),(f) efficiency $\eta$, for the coherent sector (no jumps), first order (at most one jump), and all orders. The first-order incoherent contribution is essential, whereas higher orders change the metrics by $\lesssim0.005$, which justifies the first-order truncation.
}
\label{fig:mps_bsa}
\end{figure*}

\textit{Pure dephasing.} Each emitter is subject to pure dephasing, described by the Lindblad term $\gp\mathcal{D}[\sigma^+_\mu\sigma^-_\mu]\rho$ of Eq.~\eqref{eq:diss}. Since the weak pure dephasing considered here keeps the state close to pure, we purify the density matrix rather than vectorize it as in Ref.~\cite{Matias_2026}. Over each time step, the dephasing of emitter $\mu$ is written as a Stinespring dilation~\cite{Stinespring1955,Nielsen_Chuang_2010} in which the incident time bin records whether a dephasing jump occurred and at which emitter. Because $\sigma^+_\mu\sigma^-_\mu$ is a projector, the dissipator acting for one step $\Delta t$ is reproduced exactly by a set of two Kraus operators for each emitter,
\begin{align}
    K_{0,\mu} &= e^{-\gp\Delta t\,\sigma^+_\mu\sigma^-_\mu/2} = \ket{g}\bra{g}_\mu + e^{-\gp\Delta t/2}\ket{e}\bra{e}_\mu,\\
    K_{1,\mu} &= \sqrt{1-e^{-\gp\Delta t}}\;\ket{e}\bra{e}_\mu,
\end{align}
with the usual normalization condition of  \mbox{$K_{0,\mu}^\dag K_{0,\mu}+K_{1,\mu}^\dag K_{1,\mu}=\mathbf{1}$}. Here $K_{0,\mu}$ is the no-jump propagator for emitter $\mu$ generated by the non-Hermitian term $-i\gp\sigma^+_\mu\sigma^-_\mu/2$, and $K_{1,\mu}$ collects all histories with one or more jumps of that emitter within the step, which coincide since $(\sigma^+_\mu\sigma^-_\mu)^n=\sigma^+_\mu\sigma^-_\mu$. This is the same jump unraveling used by the explicit method (Sec.~\ref{sec:method}), so the no-jump sector of the MPS is exactly the coherent sector defined there.

\textit{Jump records.} The jump register for each time step is carried by  its respective time bin. The local space of time bin $k$ is the photon occupation of the $M$ channels times its jump record $r_k$, the set of emitters that have jumped while bin $k$ passes through the network. Every bin enters the network with $r_k=\emptyset$, entirely in the coherent sector. After each layer of $U_{\rm nlin}$ acts on the $M$ emitters of the layer and the time bin, for each value of $\mu$ the state is updated as
\begin{equation}
    \ket{\psi}\ket{r_k}\; \rightarrow\; K_{0,\mu}\ket{\psi}\ket{r_k}+K_{1,\mu}\ket{\psi}\ket{r_k\cup\{\mu\}} . \label{eq:kraus_update}
\end{equation}

Different records are orthogonal, so branches with different jump histories never interfere, and the state of the light and
emitters is
\begin{equation}
    \rho=\mathrm{Tr}_{\rm rec}\ket{\Psi}\bra{\Psi},
\end{equation}
where $\ket{\Psi}$ is a pure MPS on the enlarged bins, namely a locally purified density operator whose ancilla (Kraus) indices sit on the time bins. Since a record leaves the network with its bin and is never acted on again, the bond dimension of the MPS remains close to that of the closed system, and $\rho$ is positive by construction. Repeated jumps from the same emitter are contained in the record by $K_{1,\mu}$, and we cap the number of emitters that jump within one bin at $J_{\max}$ ($J_{\max}=1$ throughout was sufficient for convergence); the dropped branches carry probability $\mathcal{O}[(\gp\Delta t)^2]$ per bin and vanish as $\Delta t\rightarrow 0$. The total number of jumps, summed over the time bins, is unrestricted, so the simulation converges to the all-orders result as $\Delta t\rightarrow 0$.

\textit{Time evolution.} In each time step the incident bin passes through the network as in the closed system. At every nonlinear layer, $U_{\rm nlin}$ is applied to the emitters and the bin, followed by the Kraus update in Eq.~\eqref{eq:kraus_update} for each emitter. The two-site tensor is then split by a singular value decomposition that swaps the bin past the emitter layer, with the orthogonality center carried by the bin. The linear layers act only on the photon index of the bin and as the identity on its record. After the last layer, the output bin is left-normalized and the orthogonality center is returned to the emitters, ready for the next bin. While the Kraus step is exact, splitting the coherent evolution and the dephasing within a step gives a local error $\mathcal{O}(\Delta t^2)$, so the accumulated error is first order in $\Delta t$.

\textit{Evaluation.} Observables act on the photon and emitter indices and as the identity on the records, which traces the records out. Detection probabilities are accumulated as each output bin leaves the network by contracting the bin with its conjugate over the record index and projecting on the photon numbers registered by each detector. Grouping records by their number of entries resolves every outcome probability by the total number of jumps $n$. This allows for the separate analysis of the $n=0$ case, the coherent sector; the $n\leq 1$ case, the first-order approximation in $\gp$; and the sum over all $n$, the full result to all orders in $\gp$. Therefore, a single simulation yields the first-order and all-orders values together, isolating the truncation, and directly producing the probability $P_{\geq 2}$ of two or more jumps that a first-order treatment omits. Coherent-sector amplitudes such as $t_N$ follow by projecting every bin on $r_k=\emptyset$ and the emitters on their ground states.

\textit{Convergence.} We use $\gamma\Delta t=0.1$ and $0.05$ and extrapolate linearly in $\Delta t$, consistent with the first-order splitting error; the extrapolation changes $P_{\geq 2}$ by about $2\%$. Singular values below $10^{-12}$ of the largest are discarded, giving a maximum bond dimension reached in these simulations of $\chi_{\max}=60$, and the total probability is conserved to $\sim10^{-4}$.

\textit{MPS benchmarking results.} 
We first test the two-channel circuits of Fig.~\ref{fig:mps_metrics}, with one photon incident in each channel. For one layer ($L=1$), the second beam splitter returns the coherent pair to one photon per channel, so pure dephasing alone produces the bunching $P(2,0)+P(0,2)=(1-P_2)/2$ [Fig.~\ref{fig:method}(a) and Appendix~\ref{app:jump}]. Adding a second emitter layer and beam splitter ($L=2$) gives the opposite case, in which Hong--Ou--Mandel interference~\cite{HongOuMandel1987,Bouchard2021,Santori2002} makes the coincidence probability $P(1,1)$ vanish at $\gp=0$. It is then produced only by jump branches that pass through a second layer and the mesh interference, the step in deep networks that the $L=1$ check cannot test. The ratio of all-orders to first-order values stays close to one [Fig.~\ref{fig:mps_metrics}(b)], reaching $1.024$ for $L=1$ and $1.14$ for $L=2$ at $\gp=0.02\gamma$. The larger ratio at $L=2$ does not reflect a large two-jump probability, which follows $P_{\geq2}\simeq W^2/2$ [Fig.~\ref{fig:method}(b)]. A two-jump branch converts about $60\%$ of its weight into coincidences, against about $17\%$ for a one-jump branch, whose remaining coherence still interferes at the last beam splitter.

We have also simulated the one- and two-layer BSAs to all orders (Fig.~\ref{fig:mps_bsa}). Up to $\gp=0.02\gamma$, the contributions beyond first order change $F$ and $F\eta$ by about $0.002$ and $\eta$ by about $0.004$, small compared with the first-order incoherent correction itself, which justifies the first-order truncation used in the main text. The one-jump MPS values agree with our explicit values ($n=240$) to within the time-grid error, at most $0.005$ in $F$ at $\gp=0.02\gamma$.

%\clearpage
\vspace{1cm}
%\newpage

%\clearpage % draft: bibliography on a fresh page
\makeatletter\immediate\write\@auxout{\string\citation{apsrev42Control}}\makeatother
\bibliographystyle{apsrev4-2}
\bibliography{refs_merged}
\end{document}